# DNN-MaPRIS: Surrogate-Symbol Phase Selection in a Single Forward Pass for Short Channel Coherence Times

**Zekeriya Uykan, Senior Member, IEEE**

College of Engineering and Technology, American University of the Middle East, Kuwait

Corresponding author: Zekeriya Uykan (e-mail: zekeriya.uykan@aum.edu.kw).

This research received no external funding.

**ABSTRACT** Surrogate-symbol transmission transforms co-channel interference into a potentially beneficial contribution to the desired signal through discrete phase optimization. However, the iterative nature of existing phase-optimization algorithms limits their applicability to rapidly varying wireless channels. This paper proposes DNN-MaPRIS, a learning-based realization of maximum phased-and-rotated interference support (MaPRIS) that moves the iterative optimization offline and determines all transmit phases in a single forward pass through parallel, compact deep neural networks. A compact effective-gain representation is derived, providing analytical insight into interference support, detection performance, and the coupling of phase decisions. Joint-decision neural architectures are further developed to lower the error rates, and learned phase configurations are shown to provide effective initializations for iterative optimization. Extensive simulations demonstrate substantial improvements in symbol and bit error rates over conventional transmission under various interference conditions, including fully blocked own channels. At medium interference, DNN-MaPRIS lowers the symbol error rate of conventional transmission by a factor of more than three and recovers about 80% of the gain of converged MaPRIS. In a reference implementation, it decides 12 times faster than converged MaPRIS. The results also demonstrate that this reduced decision latency can outweigh the performance advantage of converged iterative optimization on rapidly varying channels. At medium interference and a Doppler frequency of 1 kHz, the symbol error rate of DNN-MaPRIS is about half that of the best iterative search. This highlights the potential of DNN-MaPRIS for wireless networks with short channel coherence times.

## I. INTRODUCTION

The surrogate-symbol framework of [1] turns co-channel interference (CCI) into a useful contribution to the desired symbol. In conventional systems, CCI is a dominant limitation of dense wireless networks with aggressive frequency reuse [2]–[5]. Conventional interference management acts on power, time–frequency resources or space, for example through power control, scheduling, coordinated multipoint (CoMP) transmission [6], [7] and beamforming. When all transmitters and receivers have a single antenna and share one resource, however, the only degree of freedom left besides power is the phase of each transmitted signal. This is the degree of freedom that [1] exploits.

In [1], each transmitter replaces its data symbol by a surrogate symbol, whose phase is drawn from a discrete set and chosen from the channel matrix alone. Each receiver rotates its signal by a receiver phase, delivered over a separate control channel, before maximum-likelihood detection. The network-wide choice of the transmit phases is a combinatorial problem, the Game of Phases. The minimum phased-interference power (MiPIP) algorithm minimizes the sum of the CCI magnitudes. The maximum phased-and-rotated interference support (MaPRIS) algorithm chooses the phases so that, at every receiver, the CCI seen by the detector points as closely as possible in the direction of the desired symbol. The CCI then supports detection instead of degrading it. In the limiting case of a completely blocked own channel, the CCI is the only source of the desired-symbol component at the detector [1].

The principal practical limitation of MiPIP and MaPRIS is their online, iterative nature. Both update one transmitter at a time and revisit the network until no phase changes, after a number of sweeps that is not known in advance and depends on the channel realization. The transmit phases are a function of the channel matrix, so channel estimation, reporting, optimization and phase signaling must all be completed within the channel coherence time [1, Sec. III-C]. A slowly varying channel leaves enough time for a converged search. A rapidly varying one may not, and it may change appreciably while the search is still running. Moreover, the phases are held fixed over a coherence block, so a decision that arrives late, or a search that is stopped early, affects every symbol of the block. The decisive question is therefore not the arithmetic complexity of the search but whether a good joint phase configuration is available before the channel changes.

This paper proposes to replace the online search by a single evaluation of trained deep neural networks (DNNs), an approach we call DNN-MaPRIS. The MaPRIS search is moved into offline training, where it labels channel realizations. At run time, the channel matrix is presented once, and the phases of all transmitters are produced simultaneously by a fixed sequence of layers, without any convergence test. Here, *single forward pass* refers to one evaluation of networks of fixed depth; it implies neither a single layer nor exact optimality. The benefit sought is a short and predictable optimization latency, which opens an operating region of coherence times that are too short for a converged iterative search.

A broad line of work replaces iterative or combinatorial optimizers in wireless networks by trained neural networks that map the channel state directly to a decision. The weighted minimum mean-square-error algorithm for power control was approximated by a deep neural network in [8]. Power control and link scheduling were learned in [9], [10], and graph neural networks were designed for scalable radio resource management in [11], [12]; broader perspectives are given in [13], [14]. The Game of Phases suits this approach well. Because MaPRIS returns a unique configuration for every channel matrix, training labels can be computed offline for as many simulated channels as needed, without measurements or manual labeling.

The contributions of this paper are as follows.

- We give a self-contained summary of the surrogate-symbol framework of [1] in its own notation. It covers the surrogate symbols and receiver phases, the phased-and-rotated CCI, the effective angle, the interference support, the Game of Phases and the MaPRIS algorithm.
- We show that the detector input can be written in a compact effective-gain form, $\tilde{\tilde{\boldsymbol{s}}}_i = \left(\alpha_{ii} + |\boldsymbol{I}_i^{sur}| e^{j\boldsymbol{\Xi}_i^{\boldsymbol{eff}}}\right) \boldsymbol{s}_i + \tilde{\boldsymbol{n}}_i$, which is not stated in [1]. In this form, the CCI acts as an additional gain on the desired symbol, and the transmit phases control this complex gain without any knowledge of the data. The form gives the noise-free detection condition and explains why a decision error affects all symbols of a coherence block in the same way. It also shows two properties that matter for learning: a common rotation of all transmit phases does not change the error rates, and the $N$ phase decisions are coupled through the channel matrix. The form is an exact rearrangement of the equations of [1], not a new channel model, and it links the theory of [1] to the design of the learned predictor.
- We formulate the transmit-phase decision as $N$ coupled $K$-ary classification problems and propose DNN-MaPRIS, realized by the Interference-Support Predictor (ISP). A fixed feature stage expresses each row of the channel matrix in the frame of its own link, in which the MaPRIS cost depends on the channel only through normalized, rotated coefficients. One small fully connected network per transmitter then maps these features to the phase of its transmitter. Because the features are normalized per receiver, the labels and the predictions do not depend on the interference level of any receiver, so one trained network serves all such levels. The $N$ networks are evaluated in parallel, so all transmit phases are obtained in one forward pass, without online coordinate updates or convergence tests. MaPRIS serves as the offline labeling oracle, started from a fixed configuration so that the labels are a deterministic function of the channel.
- We formulate the coherence-time budget of the framework and derive the condition under which single-pass inference meets a deadline that a converged iterative search misses. We quantify the budget and the channel aging during the optimization for typical carrier frequencies and speeds, and we compare the sequential depth of the two computations. We illustrate the analysis with measured central processing unit (CPU) decision times and a paired channel-aging experiment. The demonstrated error-rate performance is kept separate from the latency advantage, which depends on the hardware.
- We propose joint-decision variants that address the coupling of the phase decisions while keeping a fixed computation. In a sequential bank, each network sees the interference produced by the transmitters already decided. In a learned refinement stage, applied in parallel to all transmitters, each network sees the effect of each candidate phase on the network-wide MaPRIS cost under the tentative phases of the others.
- We use the predicted configurations as initial configurations of MaPRIS. A search started from the configuration of the sequential bank ends, on average, in better local maxima than the search of the teacher from the all-zero configuration. It reaches 18%–35% lower symbol error rates (SERs) in the three scenarios with about half as many phase changes. With a budget of two searches, starting one of them from the predicted configuration lowers the SER by a further 22% compared with two random initial configurations.

- In the eight-pair, eight-phase setting of [1], at medium interference and on test channels not used in training, DNN-MaPRIS lowers the network-average SER and bit error rate (BER) from 0.18 and 0.099 with the traditional receiver to 0.053 and 0.028. It thus recovers about 80% of the gains of MaPRIS and comes within 0.006 of MiPIP and of MaPRIS stopped after one sweep. In the same setting, two optimizers adapted from complex Hopfield networks and shadow cuts [15] do not improve on the traditional receiver. An ablation indicates that, in the tested settings, the input representation matters far more than the size of the networks. At high interference, DNN-MaPRIS outperforms MiPIP with the network trained at medium interference; with all own channels blocked, it remains behind MaPRIS stopped after one sweep. With measured decision times, it outperforms all iterative searches at medium interference for the investigated maximum Doppler frequencies of 300 Hz to 3 kHz. In the two harder scenarios, it does so at 1 kHz and 3 kHz.

The paper is organized as follows. Section II reviews related work, and Section III summarizes the surrogate-symbol framework. Section IV derives the effective-gain representation and its consequences. Section V presents DNN-MaPRIS and its training, and Section VI analyzes the coherence-time budget. Section VII reports simulation results, Section VIII discusses limitations and extensions, and Section IX concludes the paper.

## II. RELATED WORK

### *A. PHASE-DOMAIN INTERFERENCE SHAPING*

The surrogate-symbol framework [1] was inspired by the shadow-cut formulation of [15]. There, each node of a directed graph with complex-valued edges is assigned one of $K$ discrete phases, and the phased inbound edges are optimized. The associated complex-valued Hopfield networks build on the theory of complex-valued neural networks [16], [17]. The transmitter and receiver apparatus is the subject of a patent application [18]. Besides MaPRIS, [1] proposes the minimum phased-interference power (MiPIP) algorithm, which minimizes the magnitude of the CCI instead of aligning it. It also analyzes the case in which every own channel is blocked.

Making interference work for the desired signal is also the idea behind constructive-interference precoding [19], [20]. There, a multi-antenna transmitter knows the data of all users and designs its precoder symbol by symbol. The interference at each user then pushes the received signal deeper into the correct decision region. Recent work keeps the precoder fixed over a block of symbol slots within the coherence interval, instead of redesigning it for every symbol [21]. Other work replaces the iterative solver by a trained network obtained by unfolding it [22]–[24], or makes the precoder robust to the channel aging between estimation and transmission [25]. The surrogate-symbol framework differs in three respects. Every node has a single antenna. No transmitter knows the data of any other transmitter. Finally, the transmit phases depend on the channel matrix only and are held fixed over a coherence block, while the data enter through the receiver phase. A comparison with dirty-paper coding and interference alignment is outside the scope of this paper.

### *B. LEARNING TO OPTIMIZE IN WIRELESS NETWORKS*

Learning a map from the channel state to the output of an iterative optimizer was proposed in [8]. There, a fully connected network was trained on the decisions of the weighted minimum mean-square-error algorithm. It reproduced most of the sum-rate performance of the algorithm at a small fraction of its run time. Ensembles of deep networks were used for power control in [9]. Convolutional networks operating on the spatial geometry of the links were trained for scheduling in [10]. Graph neural networks exploit the permutation structure of interference networks and generalize across network sizes [11], [12]. More recently, the weighted minimum mean-square-error algorithm was unfolded into a graph neural network for multiuser multiple-input multiple-output (MIMO) interference networks [26]. For beamforming in interference channels, [27] proposed a graph neural network whose features do not depend on the number of transceiver pairs. Deep reinforcement learning has been used to set the phase shifts of reconfigurable intelligent surfaces [28]. A fully connected network has also been trained to map noisy channel state information directly to their phase-shift profile [29]. The trade-offs between model-based and data-driven design are discussed in [13]. The survey [14] covers learning methods for combinatorial optimization, including the imitation of a solver, which is the approach taken here. The present problem has two distinctive features. The output is one discrete phase index per transmitter, and the effect of the decision on each detector is captured exactly by the effective gain of Section IV. Any such map acts on a channel state that ages while the decision is computed and applied. The effect of channel aging on multi-antenna systems was analyzed in [30]. Channel prediction has been combined with robust beamforming to counter outdated channel state information [31]. Section VI applies the same reasoning to the surrogate-symbol framework.

### *C. DEEP LEARNING FOR THE PHYSICAL LAYER*

An introduction to deep learning for the physical layer is given in [32]. Convolutional and lightweight networks have been trained for channel estimation [33]–[35] and for compressed channel-state feedback [36]. In each case, a learned map replaces a model-based procedure. Convolutional neural networks (CNNs) [37] are a natural choice when the input is a structured two-dimensional array. Self-attention [38] relates all parts of an input to each other. Combined with convolutional feature extraction, it has improved radio-signal recognition [39], [40]. A natural design for the present problem would therefore apply convolutional feature extraction and an attention stage to an amplitude/phase image of the channel matrix. Section VII-E shows, however, that this representation is poorly suited to the task. A small fully connected network on physically motivated features performs much better, as in e.g. [48].

## III. THE SURROGATE-SYMBOL FRAMEWORK

This section summarizes the elements of [1] that are used in the rest of the paper, in the same notation. Proofs are given in [1], whose equation numbers are quoted for cross-reference.

### *A. TRADITIONAL CO-CHANNEL SYSTEM*

Consider $N$ single-antenna transmitter–receiver (tx–rx) pairs that share one time–frequency resource. The baseband channel coefficient from tx $n$ to rx $i$ is

$$\boldsymbol{h}_{in} = \alpha_{in} e^{j\theta_{in}}, \qquad i, n = 1, \ldots, N, \tag{1}$$

and the coefficients form the channel matrix $\mathbf{H} \in \mathbb{C}^{N \times N}$; $\alpha_{ii}$ and $\theta_{ii}$ are the amplitude and the phase of the own link of pair $i$. In the traditional system, tx $i$ sends its data symbol $\boldsymbol{s}_i$, drawn from a unit-energy $M$-ary phase-shift keying ($M$-PSK) alphabet such as quadrature phase-shift keying (QPSK) with $M = 4$. Rx $i$ compensates the own-link phase before maximum-likelihood detection (MLD):

$$\tilde{\boldsymbol{s}}_i = \frac{\boldsymbol{h}_{ii}^*}{\alpha_{ii}} \boldsymbol{r}_i = \alpha_{ii} \boldsymbol{s}_i + e^{-j\theta_{ii}} (\boldsymbol{I}_i + \boldsymbol{n}_i), \tag{2}$$

where $\boldsymbol{r}_i = \boldsymbol{s}_i \boldsymbol{h}_{ii} + \boldsymbol{I}_i + \boldsymbol{n}_i$, $\boldsymbol{I}_i = \sum_{n \neq i} \boldsymbol{s}_n \boldsymbol{h}_{in}$ is the CCI and $\boldsymbol{n}_i$ is complex Gaussian noise [1, eqs. (9)–(11)]. The CCI is an additive term whose phase is set by the channel and by the data of the other users. The traditional receiver can only suffer it.

### *B. SURROGATE SYMBOLS AND RECEIVER PHASES*

The surrogate-symbol framework assigns a discrete phase to each tx and each rx. The phase set $P = \{e^{-j\varphi_k}\}_{k=1}^{K}$ contains $K$ equally spaced phases, which divide the unit circle into $K$ equal sectors. Tx $i$ is assigned the transmit phase $\varphi_{p(i)}^{tx}$, $p(i) \in \{1, \ldots, K\}$, and sends the surrogate symbol

$$\boldsymbol{s}_i^{sur} = c_i e^{j\varphi_{p(i)}^{tx}} = e^{j\varphi_{p(i)}^{rx}} \boldsymbol{s}_i \tag{3}$$

instead of $\boldsymbol{s}_i$ [1, eqs. (13)–(14)], with $c_i = 1$ as in [1]. Since $|\boldsymbol{s}_i| = 1$, (3) fixes the receiver phase as

$$\varphi_{p(i)}^{rx} = \varphi_{p(i)}^{tx} - \angle \boldsymbol{s}_i \ \ (mod\ 2\pi). \tag{4}$$

For example, with $\varphi_{p(i)}^{tx} = \pi/2$ and $\boldsymbol{s}_i = e^{j\pi/4}$, tx $i$ sends $e^{j\pi/2}$, the receiver phase is $\varphi_{p(i)}^{rx} = \pi/4$, and the rotation by $e^{-j\varphi_{p(i)}^{rx}}$ at rx $i$ restores $e^{j\pi/4}$.

Two features of this construction are essential. First, the transmit phases are computed by a central unit from $\mathbf{H}$ alone, without the data symbols and without the receiver phases [1]. The surrogate symbol of tx $i$ is therefore the same for every symbol of a coherence block. Tx $i$ sends the receiver phase (4) over a separate, CCI-free control channel. Second, rx $i$ does not need to know its transmit phase: it only applies the rotation that it receives. In [1], the received signal and the receiver phase are compared to a locked box and its key, neither of which reveals the symbol on its own.

### *C. RECEIVED SIGNAL AND DETECTOR INPUT*

With all pairs active, rx $i$ receives [1, eqs. (22)–(23)]

$$\begin{gathered} \boldsymbol{r}_i = \boldsymbol{s}_i^{sur} \boldsymbol{h}_{ii} + \boldsymbol{I}_i^{sur} + \boldsymbol{n}_i, \\ \boldsymbol{I}_i^{sur} = \sum_{n=1, n \neq i}^{N} \boldsymbol{s}_n^{sur} \boldsymbol{h}_{in}, \end{gathered} \tag{5}$$

where $\boldsymbol{I}_i^{sur}$ is the surrogate CCI. Rx $i$ compensates its own-link phase and then applies the receiver phase, $\tilde{\tilde{\boldsymbol{s}}}_i = e^{-j\varphi_{p(i)}^{rx}} (\boldsymbol{h}_{ii}^* / \alpha_{ii}) \boldsymbol{r}_i$. By (3), the MLD input is [1, eqs. (25), (44)]

$$\tilde{\tilde{\boldsymbol{s}}}_i = \alpha_{ii} \boldsymbol{s}_i + \boldsymbol{I}_i^{ph-r} + \tilde{\boldsymbol{n}}_i, \tag{6}$$

with the phased-and-rotated CCI and the rotated noise

$$\begin{gathered} \boldsymbol{I}_i^{ph-r} = e^{-j\left(\varphi_{p(i)}^{rx} + \theta_{ii}\right)} \boldsymbol{I}_i^{sur}, \\ \tilde{\boldsymbol{n}}_i = e^{-j\left(\varphi_{p(i)}^{rx} + \theta_{ii}\right)} \boldsymbol{n}_i. \end{gathered} \tag{7}$$

The rotation does not change the noise variance. Equations (2) and (6) have the same form: a desired term plus rotated CCI plus rotated noise. The MLD rule of the traditional system therefore applies unchanged [1, Prop. 1]. With a single pair, the two systems have the same BER [1, Cor. 1]. The difference lies entirely in the CCI term, which in (6) is shaped by the transmit phases of all transmitters and by the receiver phase.

### *D. EFFECTIVE ANGLE AND INTERFERENCE SUPPORT*

Write the surrogate CCI in polar form, $\boldsymbol{I}_i^{sur} = |\boldsymbol{I}_i^{sur}| e^{j\vartheta_i}$ [1, eq. (33)]. The effective angle and the rotating angle of rx $i$ are [1, eqs. (40)–(42)]

$$\begin{gathered} \boldsymbol{\Xi}_i^{\boldsymbol{eff}} = \vartheta_i - \theta_{ii} - \varphi_{p(i)}^{tx} = \vartheta_i - \boldsymbol{\gamma}_i^{rot}, \\ \boldsymbol{\gamma}_i^{rot} = \theta_{ii} + \varphi_{p(i)}^{tx}. \end{gathered} \tag{8}$$

The effective angle is computed at the central unit from $\mathbf{H}$ and the transmit phases. It is also the angle, at the detector, between the phased-and-rotated CCI and the desired symbol [1, Prop. 4]. Indeed, (4) and (7) give $\angle \boldsymbol{I}_i^{ph-r} = \vartheta_i - \theta_{ii} - \varphi_{p(i)}^{rx}$ and $\angle \boldsymbol{s}_i = \varphi_{p(i)}^{tx} - \varphi_{p(i)}^{rx}$, so that

$$\angle \boldsymbol{I}_i^{ph-r} - \angle \boldsymbol{s}_i = \boldsymbol{\Xi}_i^{\boldsymbol{eff}} \ \ (mod\ 2\pi). \tag{9}$$

The projection of $\boldsymbol{I}_i^{ph-r}$ onto $\boldsymbol{s}_i$ is the interference support [1, eqs. (46), (48)],

$$\begin{gathered} \boldsymbol{I}_i^{\boldsymbol{sup}} = \left|\boldsymbol{I}_i^{ph-r}\right| cos\left(\boldsymbol{\Xi}_i^{\boldsymbol{eff}}\right) \boldsymbol{s}_i = \beta_i \boldsymbol{s}_i, \\ \beta_i = |\boldsymbol{I}_i^{sur}| cos\left(\boldsymbol{\Xi}_i^{\boldsymbol{eff}}\right), \end{gathered} \tag{10}$$

where we used $\left|\boldsymbol{I}_i^{ph-r}\right| = |\boldsymbol{I}_i^{sur}|$. The remaining component is perpendicular to $\boldsymbol{s}_i$,

$$\boldsymbol{I}_i^{\boldsymbol{other}} = \boldsymbol{I}_i^{ph-r} - \boldsymbol{I}_i^{\boldsymbol{sup}} = j|\boldsymbol{I}_i^{sur}| sin\left(\boldsymbol{\Xi}_i^{\boldsymbol{eff}}\right) \boldsymbol{s}_i, \tag{11}$$

and the MLD input becomes [1, eq. (49)]

$$\tilde{\tilde{\boldsymbol{s}}}_i = (\alpha_{ii} + \beta_i)\, \boldsymbol{s}_i + \boldsymbol{I}_i^{\boldsymbol{other}} + \tilde{\boldsymbol{n}}_i. \tag{12}$$

The interference support is a signed quantity. It adds to the own-link amplitude when $\left|\boldsymbol{\Xi}_i^{\boldsymbol{eff}}\right| < \pi/2$ and subtracts from it otherwise; Table I lists characteristic cases. MaPRIS aims at small effective angles, where the CCI adds to the desired-symbol component and leaves only a small perpendicular residual.

TABLE I
EFFECTIVE ANGLE AND INTERFERENCE SUPPORT.

| $\boldsymbol{\Xi}_i^{\boldsymbol{eff}}$ | $\beta_i/\lvert\boldsymbol{I}_i^{sur}\rvert$ | $\lvert\boldsymbol{I}_i^{\boldsymbol{other}}\rvert/\lvert\boldsymbol{I}_i^{sur}\rvert$ | **CCI at the detector** |
| --- | --- | --- | --- |
| $0$ | $1$ | $0$ | fully constructive |
| $\pm\pi/4$ | $0.71$ | $0.71$ | partly constructive |
| $\pm\pi/2$ | $0$ | $1$ | no support |
| $\pm 3\pi/4$ | $-0.71$ | $0.71$ | partly destructive |
| $\pi$ | $-1$ | $0$ | fully destructive |

### *E. ASSUMPTIONS*

The framework rests on five assumptions [1, Sec. III-C]. Each receiver knows the channel coefficients from all transmitters (A1) and reports them to a central unit (A2). The central unit processes $\mathbf{H}$ and sends each tx its transmit-phase index (A3). Each tx sends the receiver-phase index to its rx over a separate, CCI-free control channel (A4). All of this is completed within the channel coherence time (A5). The matrix $\mathbf{H}$ is the effective channel after any other interference-management technique, such as power control or CoMP. As argued in [1], the gains of phase optimization therefore come on top of those of other techniques. Because channel knowledge is perfect, the results are performance upper bounds for practical systems; the same holds for the traditional receiver used as the reference. DNN-MaPRIS replaces only the phase optimization of A3. Channel acquisition (A1, A2), the distribution of the transmit-phase indices and the receiver-phase signaling (A4) are unchanged. A5 becomes the timing budget analyzed in Section VI.

### *F. THE GAME OF PHASES AND THE MAPRIS ALGORITHM*

Given $\mathbf{H}$ and $P$, the Game of Phases asks for the transmit phases that optimize a network-wide performance metric $J_{per}$ [1, eq. (27)],

$$\max_{\{\varphi_{p(n)}^{tx}\}_{n=1}^{N}} J_{per}\left(\boldsymbol{H}, \{\varphi_{p(n)}^{tx}\}_{n=1}^{N}\right), \tag{13}$$

over a search space of $K^N$ configurations. MiPIP minimizes the sum of the CCI magnitudes, $J_{MiPIP} = \sum_{i=1}^{N} |\boldsymbol{I}_i^{sur}|$ [1, eq. (29)]. MaPRIS maximizes the sum of the cosines of the effective angles [1, eqs. (34), (43)],

$$J_{MaPRIS} = \sum_{i=1}^{N} cos\left(\boldsymbol{\Xi}_i^{\boldsymbol{eff}}\right), \tag{14}$$

where $\boldsymbol{\Xi}_i^{\boldsymbol{eff}} = \vartheta_i - \theta_{ii} - \varphi_{p(i)}^{tx}$ by (8). MaPRIS maximizes the normalized quantity (14) rather than the signed support $\sum_i \beta_i$. Because a change of a transmit phase also changes the CCI magnitudes, positive support is encouraged on average rather than guaranteed at every receiver.

Like MiPIP, MaPRIS updates the transmit phases asynchronously, one transmitter at a time, and stops when no phase changes [1, Table 4]. In each update, tx $i$ evaluates its $K$ candidate phases with the phases of all other transmitters fixed and takes the candidate that maximizes the network-wide cost (14). It changes its phase only if the cost strictly increases. By [1, Prop. 3], the cost (14) increases monotonically. The search therefore reaches, in a finite number of updates, a configuration that no change of a single transmit phase can improve. Such a configuration is not in general a global maximum. One candidate evaluation costs $O(N)$ operations, one sweep over the transmitters $O(N^2K)$, and $T$ sweeps $O(TN^2K)$ [1, Table 5]. The number of sweeps $T$ depends on $\mathbf{H}$ and on the initial phases. In DNN-MaPRIS, MaPRIS is run offline, and the transmit phases that it returns are the labels used in Section V. Only the hybrid variant of Section V-F and the warm-started mode of Section V-G also run MaPRIS online. Except in these two modes, MaPRIS starts from the configuration in which all transmit phases are zero. It visits the transmitters in the order $1, \ldots, N$ and runs until a sweep changes no phase. On the medium-CCI test channels of Section VII, it stops after 3.5 sweeps on average and after at most 11, with 8.8 phase changes on average. Because the initial configuration is fixed, the returned phases are a deterministic function of $\mathbf{H}$.

### *G. FULLY BLOCKED OWN CHANNELS*

The extreme case $\boldsymbol{h}_{ii} = 0$ for all $i$ motivates the framework [1, Sec. V]. The own-link compensation is then replaced by unity gain, that is, $\theta_{ii} := 0$, and (12) reduces to $\tilde{\tilde{\boldsymbol{s}}}_i = \beta_i \boldsymbol{s}_i + \boldsymbol{I}_i^{\boldsymbol{other}} + \tilde{\boldsymbol{n}}_i$ [1, eq. (58)]. The entire desired-symbol component is then supplied by the CCI, aligned by MaPRIS. Section VII-G evaluates the learned predictor in this case as well.

## IV. A COMPACT EFFECTIVE-GAIN REPRESENTATION

Equation (12) describes the MLD input by three components. This section shows that the same input can be written as the desired symbol multiplied by a single complex gain. The representation follows from the relations of [1] in two steps, but it is not stated there. It is the lens through which we view the learning problem in the rest of the paper.

### *A. DERIVATION*

Because $c_i = 1$ and $|\boldsymbol{s}_i| = 1$, the surrogate-symbol relation (3) gives $e^{j\varphi_{p(i)}^{rx}} = e^{j\varphi_{p(i)}^{tx}} \boldsymbol{s}_i^*$, that is,

$$e^{-j\varphi_{p(i)}^{rx}} = \boldsymbol{s}_i\, e^{-j\varphi_{p(i)}^{tx}}. \tag{15}$$

The receiver-side rotation thus combines the transmit phase with the data symbol. Substituting (15) and the polar form of $\boldsymbol{I}_i^{sur}$ into (7) gives $\boldsymbol{I}_i^{ph-r} = \boldsymbol{s}_i \, e^{-j\left(\varphi_{p(i)}^{tx}+\theta_{ii}\right)} |\boldsymbol{I}_i^{sur}| \, e^{j\vartheta_i}$, that is, by the definition (8) of the effective angle,

$$\boldsymbol{I}_i^{ph-r} = |\boldsymbol{I}_i^{sur}| \, e^{j\boldsymbol{\Xi}_i^{eff}} \, \boldsymbol{s}_i. \tag{16}$$

The phased-and-rotated CCI is thus the desired symbol itself, scaled by $|\boldsymbol{I}_i^{sur}|$ and rotated by $\boldsymbol{\Xi}_i^{eff}$. Substituting (16) into (6) gives

$$\tilde{\tilde{\boldsymbol{s}}}_i = \alpha_{ii}\boldsymbol{s}_i + |\boldsymbol{I}_i^{sur}| \, e^{j\boldsymbol{\Xi}_i^{eff}} \, \boldsymbol{s}_i + \tilde{\boldsymbol{n}}_i, \tag{17}$$

and collecting the two terms in $\boldsymbol{s}_i$ yields the compact form of the MLD input:

$$\boxed{\tilde{\tilde{\boldsymbol{s}}}_i = \left(\alpha_{ii} + |\boldsymbol{I}_i^{sur}| \, e^{j\boldsymbol{\Xi}_i^{eff}}\right) \boldsymbol{s}_i + \tilde{\boldsymbol{n}}_i.} \tag{18}$$

We call

$$\kappa_i \triangleq \alpha_{ii} + |\boldsymbol{I}_i^{sur}| \, e^{j\boldsymbol{\Xi}_i^{eff}} \tag{19}$$

the effective gain of pair $i$, so that $\tilde{\tilde{\boldsymbol{s}}}_i = \kappa_i \boldsymbol{s}_i + \tilde{\boldsymbol{n}}_i$.

**Equation** (18) **shows explicitly that the co-channel interference can become an additional contribution to the desired symbol.** In the traditional receiver (2), the CCI is a disturbance added to $\alpha_{ii}\boldsymbol{s}_i$. In the surrogate-symbol receiver, it is a second term proportional to $\boldsymbol{s}_i$ itself, with the complex coefficient $|\boldsymbol{I}_i^{sur}|e^{j\boldsymbol{\Xi}_i^{eff}}$. The transmit phases determine this coefficient. **The Game of Phases is therefore a game over the factors** $|\boldsymbol{I}_i^{sur}|e^{j\boldsymbol{\Xi}_i^{eff}}$**,** $i = 1, \ldots, N$**, and MaPRIS optimizes them without any knowledge of the data.** Fig. 1(a) illustrates the decomposition.

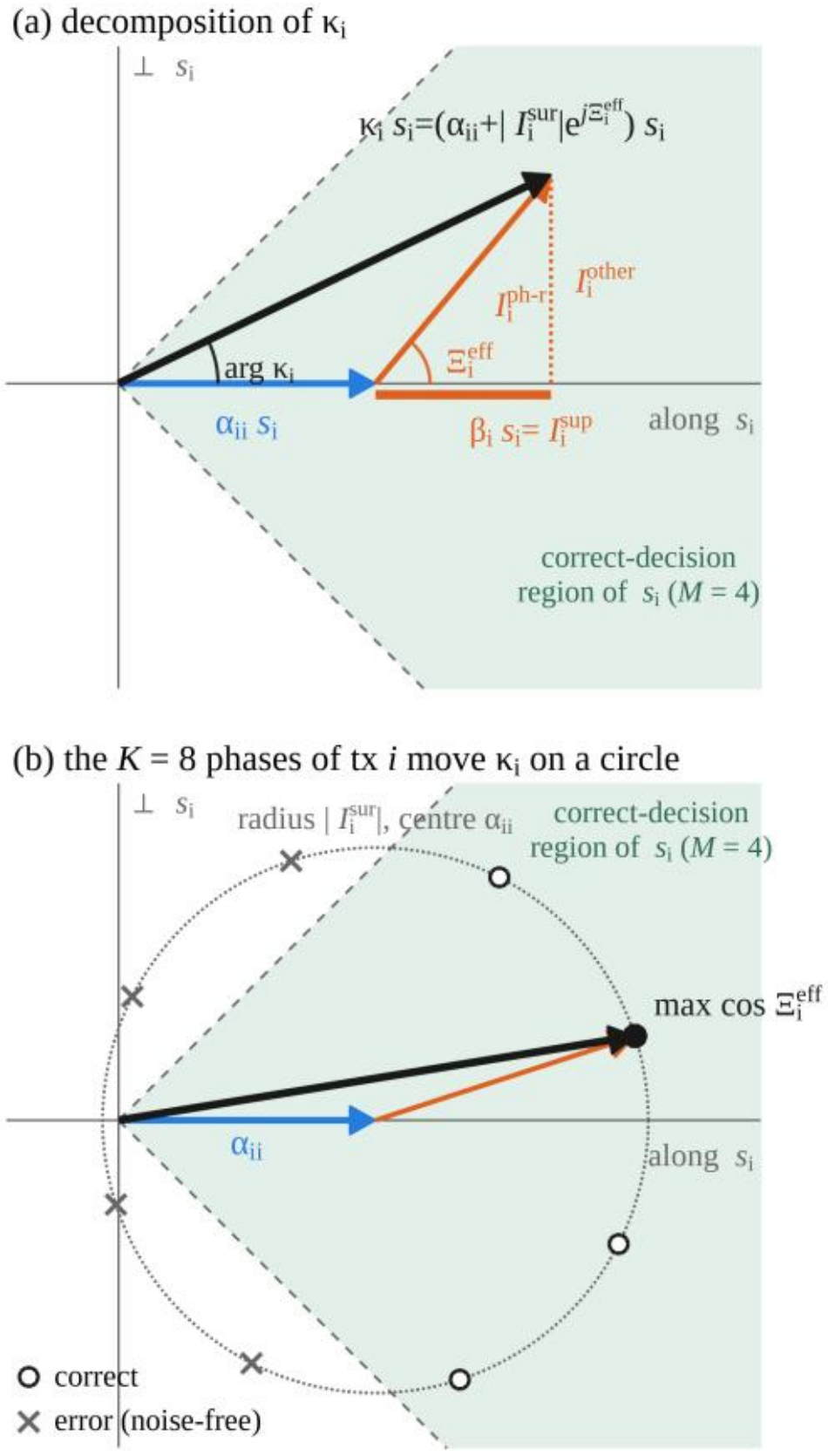

**FIGURE 1. Effective-gain representation (18) in the frame aligned with $\boldsymbol{s}_i$ (every quantity multiplied by $s_i^*$). The shaded sector is the noise-free decision region of $\boldsymbol{s}_i$ for QPSK. (a) $\boldsymbol{\kappa}_i$ is the sum of the own-link term $\boldsymbol{\alpha}_{ii}$ and the interference term $|\boldsymbol{I}_i^{sur}|e^{j\boldsymbol{\Xi}_i^{eff}}$, whose projections are the interference support $\boldsymbol{\beta}_i$ and the residual $|\boldsymbol{I}_i^{other}|$. (b) For fixed phases of the other transmitters, the $\boldsymbol{K} = \mathbf{8}$ phases of tx $\boldsymbol{i}$ move $\boldsymbol{\kappa}_i$ over eight points of a circle of radius $|\boldsymbol{I}_i^{sur}|$ centered at $\boldsymbol{\alpha}_{ii}$. The point that maximizes $\mathbf{cos}\boldsymbol{\Xi}_i^{eff}$ lies inside the decision region. Numerical values are illustrative.**

## *B. REMARKS*

*Consistency with the original framework.* The real part of the effective gain is $\mathrm{Re}\{\kappa_i\} = \alpha_{ii} + \beta_i$, and its imaginary part produces $j \, \mathrm{Im}\{\kappa_i\} \, \boldsymbol{s}_i = \boldsymbol{I}_i^{other}$. Equation (18) is thus (12) with the support and the residual merged into one coefficient. With a blocked own channel ($\alpha_{ii} = 0, \theta_{ii} := 0$), $\kappa_i = |\boldsymbol{I}_i^{sur}|e^{j\boldsymbol{\Xi}_i^{eff}}$, and (18) reproduces [1, eq. (58)]: the effective gain then consists of CCI only.

*Data independence.* The effective gain depends only on $\mathbf{H}$ and on the transmit phases $\{\varphi_{p(n)}^{tx}\}_{n=1}^{N}$. It depends neither on the data symbols nor on the receiver phases. Over a coherence block, the surrogate-symbol receiver therefore turns the interference network into $N$ parallel scalar channels $\tilde{\tilde{\boldsymbol{s}}}_i = \kappa_i \boldsymbol{s}_i + \tilde{\boldsymbol{n}}_i$ with constant gains. In the traditional receiver (2), by contrast, the CCI changes from symbol to symbol with the data of the other users.

*What MiPIP and MaPRIS act on.* The magnitude $|\boldsymbol{I}_i^{sur}|$ is set by the phases of the transmitters $n \neq i$, whereas $\boldsymbol{\Xi}_i^{eff}$ depends on all transmit phases. MiPIP shrinks the magnitude of the coefficient in (19). MaPRIS instead rotates it toward the positive real axis by maximizing $\sum_i \cos \boldsymbol{\Xi}_i^{eff}$, without weighting the receivers by $|\boldsymbol{I}_i^{sur}|$. Neither algorithm optimizes the effective gain directly; Section VIII returns to this point.

### C. NOISE-FREE DETECTION AND BLOCK-SYSTEMATIC ERRORS

For a unit-energy $M$-PSK alphabet, the decision region of $\boldsymbol{s}_i$ is the sector of half-angle $\pi/M$ centered on $\boldsymbol{s}_i$. Equation (18) then yields the following result.

**Corollary 1:** *In the absence of noise and for* $\kappa_i \neq 0$*, the MLD at rx* $i$ *returns* $\boldsymbol{s}_i$ *if and only if*

$$|arg\kappa_i| < \pi/M. \tag{20}$$

*For QPSK (*$M = 4$*), condition* (20) *is equivalent to* $\alpha_{ii} + \beta_i > |\boldsymbol{I}_i^{\boldsymbol{other}}|$*; with a blocked own channel and* $\boldsymbol{I}_i^{sur} \neq 0$*, it is equivalent to* $|\boldsymbol{\Xi}_i^{\boldsymbol{eff}}| < \pi/4$*. Moreover,* $|\boldsymbol{\Xi}_i^{\boldsymbol{eff}}| < \pi/M$ *is sufficient for* (20)*, whatever the value of* $|\boldsymbol{I}_i^{sur}|$*.*

*Proof:* With $\tilde{\boldsymbol{n}}_i = 0$, the MLD input is $\kappa_i \boldsymbol{s}_i$, whose angle relative to $\boldsymbol{s}_i$ is $\mathrm{arg}\kappa_i$. It lies in the decision region of $\boldsymbol{s}_i$ if and only if this angle is smaller than $\pi/M$ in magnitude. For $M = 4$, $|\mathrm{arg}\kappa_i| < \pi/4$ means $\mathrm{Re}\{\kappa_i\} > |\mathrm{Im}\{\kappa_i\}|$, that is, $\alpha_{ii} + \beta_i > |\boldsymbol{I}_i^{sur}||\mathrm{sin}\boldsymbol{\Xi}_i^{\boldsymbol{eff}}| = |\boldsymbol{I}_i^{\boldsymbol{other}}|$. With $\alpha_{ii} = 0$, $\mathrm{arg}\kappa_i = \boldsymbol{\Xi}_i^{\boldsymbol{eff}}$. Finally, if $|\boldsymbol{\Xi}_i^{\boldsymbol{eff}}| < \pi/M \leq \pi/2$, then $\mathrm{Re}\{\kappa_i\} \geq |\boldsymbol{I}_i^{sur}|\mathrm{cos}\boldsymbol{\Xi}_i^{\boldsymbol{eff}} \geq 0$ because $\alpha_{ii} \geq 0$, and $|\mathrm{tan}(\mathrm{arg}\kappa_i)| \leq |\mathrm{tan}\boldsymbol{\Xi}_i^{\boldsymbol{eff}}|$, so that $|\mathrm{arg}\kappa_i| \leq |\boldsymbol{\Xi}_i^{\boldsymbol{eff}}| < \pi/M$. ■

The last statement of Corollary 1 is the precise sense in which an aligned CCI is harmless. An interference term within $\pi/M$ of the desired symbol cannot cause a noise-free decision error, however strong it is. The statement concerns noise-free decisions only. It does not imply that the post-detection signal-to-interference-plus-noise ratio (SINR) grows with the CCI power when $\alpha_{ii} > 0$, because the residual $|\boldsymbol{I}_i^{\boldsymbol{other}}|$ grows with $|\boldsymbol{I}_i^{sur}|$ as well.

*Block-systematic errors.* The effective gain $\kappa_i$ is constant over a coherence block, and the noise is weak in the interference-limited regime. The decisions of rx $i$ within a block are therefore either all correct, when (20) holds with a margin, or all wrong in the same way. If $\mathrm{arg}\kappa_i$ lies in the sector centered on $2\pi m/M$ with $m \neq 0$, every symbol of the block is detected as the rotated symbol $e^{j2\pi m/M}\boldsymbol{s}_i$. The average SER of a surrogate-symbol scheme is then essentially the probability that $\kappa_i$ falls outside the correct sector, an outage-like quantity determined by the transmit phases. For a learned predictor, what matters is therefore not whether every predicted phase index equals its label, but whether the predicted configuration places each $\kappa_i$ inside its correct sector.

### D. THE ROLE OF EACH TRANSMITTER AND THE COUPLING OF DECISIONS

Fix the phases of all transmitters except tx $i$. By (5), $\boldsymbol{I}_i^{sur}$ does not contain $\boldsymbol{s}_i^{sur}$, so $|\boldsymbol{I}_i^{sur}|$ and $\vartheta_i$ do not depend on $\varphi_{p(i)}^{tx}$. As $\varphi_{p(i)}^{tx}$ runs over $P$, $\boldsymbol{\Xi}_i^{\boldsymbol{eff}}$ takes $K$ values spaced by $2\pi/K$. Then $\kappa_i$ moves over $K$ equally spaced points of the circle of radius $|\boldsymbol{I}_i^{sur}|$ centered at $\alpha_{ii}$ (Fig. 1(b)). One of these points satisfies $|\boldsymbol{\Xi}_i^{\boldsymbol{eff}}| \leq \pi/K$. When $K > M$, as in the setting of [1] with $K = 8$ and $M = 4$, Corollary 1 guarantees that each receiver, considered alone, can be served without noise-free errors by its own transmitter.

The difficulty of the Game of Phases lies in the coupling. Through the term $\boldsymbol{s}_i^{sur}\boldsymbol{h}_{ni}$, the phase of tx $i$ also enters the surrogate CCI $\boldsymbol{I}_n^{sur}$ of every other receiver $n \neq i$, and hence both $|\boldsymbol{I}_n^{sur}|$ and $\boldsymbol{\Xi}_n^{\boldsymbol{eff}}$. The phase that serves rx $i$ best may rotate the interference at other receivers out of their correct sectors. A transmit-phase configuration is therefore a joint decision that depends on the whole channel matrix. The best phase of tx $i$ depends on row $i$ of $\mathbf{H}$, through $\theta_{ii}$ and $\vartheta_i$, and on column $i$, through its effect on the other receivers. A learned predictor must therefore see the whole channel matrix, even when it outputs the phase of a single transmitter, as each network of Section V does.

### E. COMMON-ROTATION INVARIANCE

The following property is immediate from (8) and (18), but it has a direct consequence for supervised learning.

**Proposition 1:** *Let* $\psi = 2\pi k/K$ *for an integer* $k$*, and add* $\psi$ *to every transmit phase,* $\varphi_{p(n)}^{tx} \rightarrow \varphi_{p(n)}^{tx} + \psi$*,* $n = 1, \ldots, N$*. Then* $|\boldsymbol{I}_i^{sur}|$*,* $\boldsymbol{\Xi}_i^{\boldsymbol{eff}}$ *and* $\kappa_i$*,* $i = 1, \ldots, N$*, are unchanged. Hence so are* $J_{MaPRIS}$*,* $J_{MiPIP}$ *and, with the receiver phases recomputed from* (4)*, the SER and BER of every receiver.*

*Proof:* Because $P$ consists of $K$ equally spaced phases, the shift maps $P$ onto itself. Every surrogate symbol is multiplied by $e^{j\psi}$, so $\boldsymbol{I}_i^{sur} \rightarrow e^{j\psi}\boldsymbol{I}_i^{sur}$: its magnitude is unchanged and $\vartheta_i \rightarrow \vartheta_i + \psi$. In (8), the shifts of $\vartheta_i$ and $\varphi_{p(i)}^{tx}$ cancel, so $\kappa_i$ in (19) is unchanged. By (18), the MLD input changes only through the rotated noise $\tilde{\boldsymbol{n}}_i$, whose distribution is circularly symmetric and hence unchanged. ■

Every configuration therefore belongs to a class of $K$ configurations with identical performance, and the $K^N$ configurations form exactly $K^{N-1}$ such classes. The optimum of the Game of Phases is never unique. A search such as MaPRIS may return any member of the optimal class, depending on its initialization. For a classifier trained to reproduce the label of each transmitter, this ambiguity appears as label noise that does not reflect any difference in performance. It is removed by canonical labels, obtained by rotating every label so that tx 1 has a fixed phase. Canonical labels also reduce the output space from $K^N$ to $K^{N-1}$ configurations. Alternatively, the loss can take the minimum over the $K$ rotations of the label. A search started from a fixed configuration avoids the ambiguity in a different way. Its result is a deterministic function of $\mathbf{H}$, so equivalent channels never receive differently rotated labels. This is the teacher used in Section VII. A teacher that combines runs from several random initializations returns a randomly rotated member of the best class it finds and therefore needs canonical labels. Section VII-E compares the two.

## V. DNN-MAPRIS: THE INTERFERENCE-SUPPORT PREDICTOR

### *A. LEARNING PROBLEM*

Let $\boldsymbol{p} = (p(1), \ldots, p(N)) \in \{1, \ldots, K\}^N$ denote the phase indices returned by MaPRIS for a channel matrix $\mathbf{H}$. DNN-MaPRIS predicts $\boldsymbol{p}$ from $\mathbf{H}$ with $N$ networks $g_{\boldsymbol{w}_i}$, $i = 1, \ldots, N$, one per transmitter, each with its own trainable parameters $\boldsymbol{w}_i$. Every network sees the whole channel matrix, arranged from the point of view of its own transmitter (Section V-B). Network $i$ produces $K$ scores $z_{i,k}$, which a softmax converts into a probability distribution over the phases of tx $i$,

$$q_{i,k}(\boldsymbol{H}; \boldsymbol{w}_i) = \frac{e^{z_{i,k}}}{\sum_{k'=1}^{K} e^{z_{i,k'}}}, \qquad k = 1, \ldots, K. \tag{21}$$

Network $i$ is trained on a set $\mathcal{D}$ of labeled channel realizations by minimizing the cross-entropy

$$\mathcal{L}_i(\boldsymbol{w}_i) = -\frac{1}{|\mathcal{D}|} \sum_{(\boldsymbol{H}, \boldsymbol{p}) \in \mathcal{D}} ln\, q_{i,p(i)}(\boldsymbol{H}; \boldsymbol{w}_i) \tag{22}$$

for $i = 1, \ldots, N$. Because the parameter sets are disjoint, minimizing the $N$ losses separately is equivalent to minimizing their sum. At inference, tx $i$ is assigned the phase of index $\hat{p}(i) = \mathrm{argmax}_k q_{i,k}$. The $N$ networks are evaluated in parallel, so the complete configuration $\widehat{\boldsymbol{p}}$ is obtained in one forward pass. The decisions are coupled only through the common channel matrix. Network $i$ must infer from $\mathbf{H}$ alone the phase that MaPRIS assigns to tx $i$, which by Section IV-D depends on the phases of all other transmitters. Two properties make the task well suited to supervised learning. MaPRIS returns a label for every channel matrix, so training data of any size can be generated by simulation. The outputs are discrete classes, so no continuous output has to be projected onto $P$.

### *B. INPUT FEATURES*

The input representation follows from the structure of the MaPRIS cost. For each receiver, define the rotated and normalized cross-link coefficients

$$\boldsymbol{G}_{in} = \frac{e^{-j\theta_{ii}} \boldsymbol{h}_{in}}{(\sum_{m \neq i} \alpha_{im}^2)^{1/2}}, \quad n \neq i, \qquad \boldsymbol{G}_{ii} = 0, \tag{23}$$

which express row $i$ of $\mathbf{H}$ in the frame of the own link of pair $i$. By (5), $e^{-j\theta_{ii}} \boldsymbol{I}_i^{sur}$ is a positive multiple of $\sum_n \boldsymbol{G}_{in}\, e^{j\varphi_{p(n)}^{tx}}$, so the effective angle (8) becomes

$$\boldsymbol{\Xi}_i^{eff} = arg\left( \sum_{n=1}^{N} \boldsymbol{G}_{in}\; e^{j\varphi_{p(n)}^{tx}} \right) - \varphi_{p(i)}^{tx}. \tag{24}$$

The MaPRIS cost (14), and hence the label, therefore depends on $\mathbf{H}$ only through the matrix $\boldsymbol{G} = [\boldsymbol{G}_{in}]$. It is unchanged by the own-link amplitudes, by a positive scaling of the cross links of any receiver and by a common rotation of all coefficients that enter a receiver, its own link included. It does change, however, with the own-link phase alone. Rotating $\boldsymbol{h}_{ii}$ by $\delta_i$ with the cross links fixed rotates row $i$ of $\boldsymbol{G}$ by $-\delta_i$ and, by (24), changes $\boldsymbol{\Xi}_i^{eff}$ by $-\delta_i$. A network that receives $\mathbf{H}$ directly would have to learn these invariances; the features remove them by construction. In particular, with the own links fixed, the labels and the predictions of a network trained on the features are the same for every interference level of every receiver. Section VII-G confirms this property. MiPIP lacks this property. Its cost weights the receivers by their CCI magnitudes. A common scaling of all cross links therefore leaves its result unchanged, but different scalings at different receivers in general do not. For the predictions, the invariance does not extend to the own-link amplitudes, which enter the features through $\alpha_{ii}$. With blocked own channels, $\theta_{ii} := 0$ and $\alpha_{ii} = 0$ (Section III-G), and (23) remains defined.

The feature vector $\boldsymbol{x}_i$ of network $i$ collects, as real and imaginary parts, row $i$ of $\boldsymbol{G}$, $\boldsymbol{G}_{i,:} = (\boldsymbol{G}_{i1}, \ldots, \boldsymbol{G}_{iN})$, and column $i$, $\boldsymbol{G}_{:,i} = (\boldsymbol{G}_{1i}, \ldots, \boldsymbol{G}_{Ni})$, the vectors $\boldsymbol{r} = (\boldsymbol{r}_1, \ldots, \boldsymbol{r}_N)$ and $\boldsymbol{c} = (\boldsymbol{c}_1, \ldots, \boldsymbol{c}_N)$ of the row sums $\boldsymbol{r}_n = \sum_m \boldsymbol{G}_{nm}$ and the column sums $\boldsymbol{c}_n = \sum_m \boldsymbol{G}_{mn}$, and the entries $\boldsymbol{r}_i$ and $\boldsymbol{c}_i$ once more. It also contains the second-order term $\boldsymbol{t}_i = \sum_n \boldsymbol{G}_{in}\, \boldsymbol{r}_n$, the own-link amplitude $\alpha_{ii}$ and a constant:

$$\boldsymbol{x}_i = (\boldsymbol{G}_{i,:},\, \boldsymbol{G}_{:,i},\, \boldsymbol{r}_i,\, \boldsymbol{c}_i,\, \boldsymbol{t}_i,\, 1,\, \alpha_{ii},\, \boldsymbol{r},\, \boldsymbol{c}) \in \mathbb{R}^{8N+9}, \tag{25}$$

that is, 73 real numbers for $N = 8$, each standardized with its mean and standard deviation over the training set. The constant entry and the entries $\boldsymbol{G}_{ii} = 0$ are the same for every channel; after standardization they vanish and carry no information. Row $i$ determines the effective angle of rx $i$ by (24). Column $i$ describes how the phase of tx $i$ enters the CCI of the other receivers, the coupling of Section IV-D. The row sum $\boldsymbol{r}_n$ is the normalized, phased CCI of rx $n$ when all transmit phases are zero, which is the configuration from which the teacher starts. The term $\boldsymbol{t}_i$ weights row $i$ by these initial interference phasors. In line with [1], no data symbols, receiver phases or transmit phases are used. The features are therefore available to the central unit of assumption A3 as soon as the channel has been reported. The feature stage has no trainable parameters, and its cost is of the order of $4N^2$ complex operations.

### *C. ARCHITECTURE*

Fig. 2 and Table II summarize the architecture. Each network is a fully connected feedforward DNN, also known as a multilayer perceptron (MLP). It has two hidden layers of 16 units with rectified linear unit (ReLU) activation, followed by a layer with $K$ outputs and the softmax (21). MLP thus names the type of the DNNs of DNN-MaPRIS, not an alternative to them; Section VII-E compares them with DNNs of another type, CNNs. The networks are deliberately small. Section VII-E shows that wider networks do not lower the error rates. It also shows that a convolutional network with an attention stage, applied to an amplitude/phase image of $\mathbf{H}$, performs much worse than this small network on the features (25).

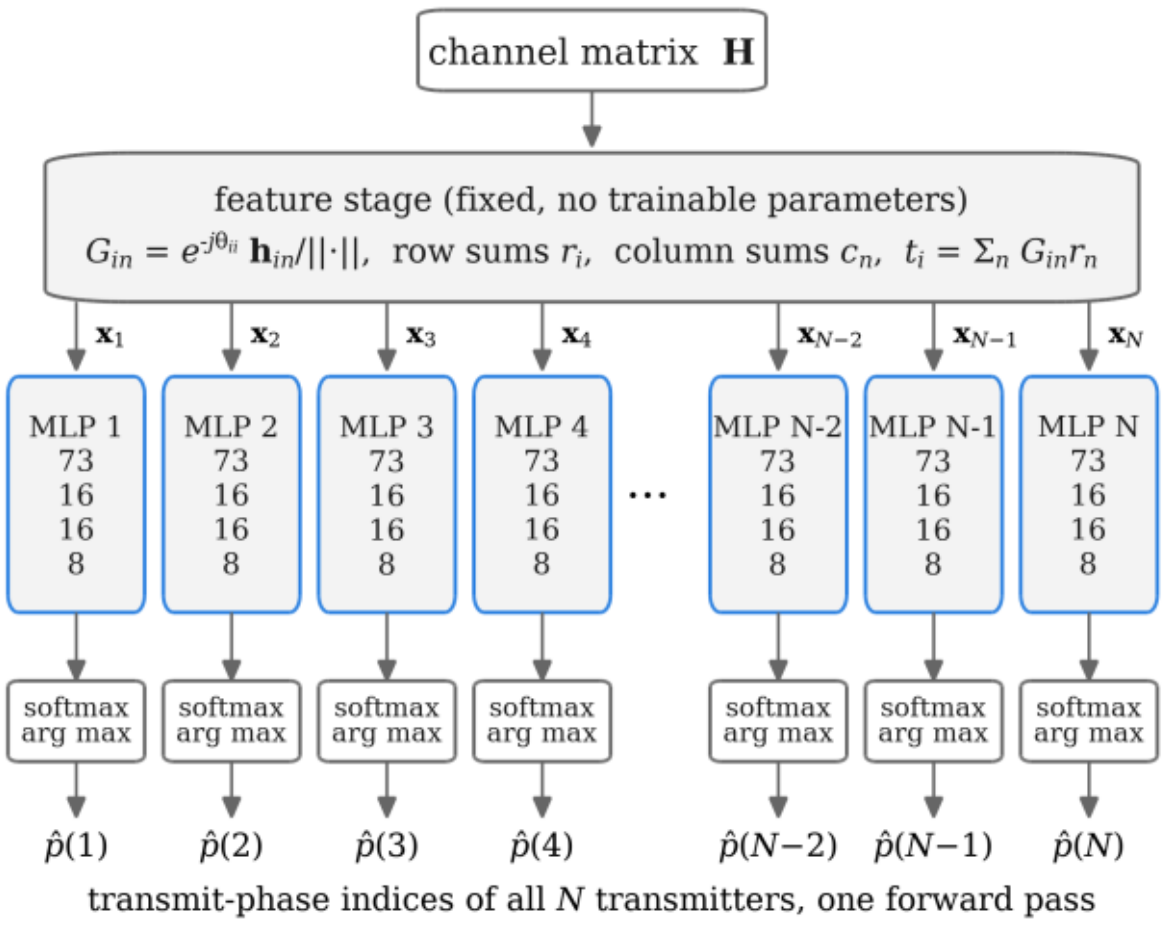

**FIGURE 2. Architecture of DNN-MaPRIS, the Interference-Support Predictor (ISP). A fixed feature stage expresses the channel matrix in the frame of each own link, (23)–(25). One DNN per transmitter, a multilayer perceptron (MLP), maps its feature vector $\boldsymbol{x}_i$ to the phase index of tx $i$. The $N$ networks, evaluated in parallel, produce the phases of all transmitters in one forward pass.**

TABLE II
LAYERS OF ONE ISP NETWORK FOR $N = 8$ AND $K = 8$.

| Layer | Configuration | Output size | Parameters |
| --- | --- | --- | --- |
| Input | features $\boldsymbol{x}_i$, (25), standardized | 73 | – |
| Fully connected 1 | 16 units, ReLU | 16 | 1,184 |
| Fully connected 2 | 16 units, ReLU | 16 | 272 |
| Fully connected 3 | $K$ outputs | 8 | 136 |
| Softmax | over the $K$ phases of tx $i$ | 8 | – |
| Output | arg max | 1 index | – |
| Total | one network | | 1,592 |

Parameter counts include all biases. DNN-MaPRIS uses $N = 8$ such networks, with 12,736 parameters in total; the feature stage has none.

### D. TRAINING

DNN-MaPRIS is trained offline, as summarized in Algorithm **1**. Channel matrices are drawn from the fading model of Section VII-A, and MaPRIS is run on each of them from the all-zero configuration (Section III-F). The resulting (channel, label) pairs form the data sets. The training, validation and test sets contain 60,000, 5,000 and 10,000 channel realizations, drawn independently with separate random seeds. The networks are trained with the Adam optimizer with decoupled weight decay (AdamW) [41], a learning rate of $2 \cdot 10^{-3}$ and a decoupled weight decay of $10^{-3}$. Training uses mini-batches of 4,096 samples, reshuffled in every epoch, for 300 epochs. The $N$ networks are trained simultaneously with a common mini-batch order, which is equivalent to training them separately because their parameters are disjoint.

The cross-entropy (22) counts every disagreement with the label, whereas only the configurations that move some $\kappa_i$ out of its correct sector cause errors (Section IV-C). After each epoch, we therefore evaluate the predicted configurations on the validation set by the fraction of receiver–channel pairs that violate the noise-free detection condition (20). We keep the parameters with the lowest value (epoch 157). The validation set serves only this selection, and the test set is used once, for the results of Section VII. The simulator is implemented in Python with NumPy [42] and PyTorch [43]. Training all eight networks takes about one minute on a four-core CPU, and labeling the 75,000 channels takes a few seconds. Apart from the hybrid variant and the warm-started mode of Sections V-F and V-G, MaPRIS is not run at inference time.

**Algorithm 1:** Offline training of DNN-MaPRIS

**Input:** channel model, phase set $P$, data-set size $D$
1: **for** $d = 1, \ldots, D$ **do**
    2: draw $\mathbf{H}^{(d)}$ from the channel model
    3: run MaPRIS on $\mathbf{H}^{(d)}$ from the all-zero configuration and record $\boldsymbol{p}^{(d)}$
    4: (only for a teacher with random initializations) rotate $\boldsymbol{p}^{(d)}$ so that $p^{(d)}(1) = 1$ (Proposition 1)
    5: form the feature vectors $\boldsymbol{x}_i^{(d)}$, $i = 1, \ldots, N$, by (25)
6: **end for**
7: split the pairs $\left(\mathbf{H}^{(d)}, \boldsymbol{p}^{(d)}\right)$ into disjoint training, validation and test sets
8: **for** $i = 1, \ldots, N$: minimize (22) on the training set; keep the parameters that minimize the fraction of violations of (20) on the validation set
**Output:** trained parameters $\boldsymbol{w}_1, \ldots, \boldsymbol{w}_N$

### E. DEPLOYMENT AND RUN-TIME COST

At run time, the central unit of assumption A3 forms the features (25) from the current channel matrix, evaluates the $N$ networks once, in parallel, and sends the phase indices to the transmitters. The receiver-phase signaling of [1] (A4) is unchanged. No phase-update sweep, candidate search or convergence test is executed online; the joint-decision variants of Section V-F add a fixed number of coupled steps. One network of Table II needs 1,552 multiply–accumulate operations (MACs), and the $N = 8$ networks together need 12,416 MACs, plus about $4N^2 = 256$ complex operations for the features. MaPRIS, by comparison, needs on the order of $TN^2K = 512\,T$ elementary operations for $T$ sweeps [1, Table 5]. On the test channels of Section VII, this is about $1.8 \times 10^3$ on average and $5.6 \times 10^3$ at most.

DNN-MaPRIS is therefore not cheaper than MaPRIS in operation count, and we do not claim that it is; both computations are small. The advantage of DNN-MaPRIS lies in the structure of the computation, which Section VI analyzes. The forward pass has a fixed sequence of layers whose length does not depend on the channel. It consists of dense operations that run in parallel, and it produces the phases of all transmitters simultaneously. MaPRIS, in contrast, performs a channel-dependent number of updates, each of which depends on the result of the previous one.

### F. JOINT-DECISION VARIANTS

The $N$ networks of Table II decide independently. Network $i$ does not know the phases chosen by the others, although the label of tx $i$ is good only jointly with them (Section IV-D). Section VII-E suggests, and Section VII-H confirms, that this, rather than the size of the networks, limits the accuracy. We therefore consider three ways of coupling the decisions while keeping a fixed sequence of computations.

*Sequential bank* (G-seq). The transmitters are decided in the order $1, \ldots, N$, the order in which MaPRIS visits them. Network $i$ receives, besides $\boldsymbol{x}_i$, the normalized interference that the transmitters already decided produce at every receiver,

$$\boldsymbol{S}_n^{(i)} = \sum_{m<i} \boldsymbol{G}_{nm} \, e^{j\varphi_{\hat{p}(m)}^{tx}}, \qquad n = 1, \ldots, N, \tag{26}$$

as $2N$ real numbers. During training, the phases of tx $1, \ldots, i-1$ are those of the label (teacher forcing); at run time, they are the decisions of networks $1, \ldots, i-1$. Each network has 89 inputs, two hidden layers of 16 units and 1,848 parameters, and the bank needs $N$ network evaluations in sequence.

*Refinement stage* (G-$R$). After the independent bank, a second bank of $N$ networks revises all phases at once. For the current configuration $\hat{\boldsymbol{p}}$, network $i$ receives, besides $\boldsymbol{x}_i$, the change of the MaPRIS cost when tx $i$ alone takes phase $k$,

$$\Delta_i(k) = J_{MaPRIS}(\hat{\boldsymbol{p}} \,|\, p(i) = k) - J_{MaPRIS}(\hat{\boldsymbol{p}}), \qquad k = 1, \ldots, K, \tag{27}$$

its current phase (one-hot), $\cos \boldsymbol{\Xi}_n^{\boldsymbol{eff}}$ of every receiver and the normalized interference phasor of its own receiver, 99 inputs in total. It outputs the phase of tx $i$ through two hidden layers of 32 units (4,520 parameters). The stage is trained on the configurations that the independent bank predicts for the training channels, with the MaPRIS labels as targets. The same stage can be applied repeatedly; G-$R$ denotes $R$ passes in total, the first being the independent bank. Within a pass, all $N$ networks and all $NK$ values (27) are computed in parallel, so the number of passes, not $N$, sets the sequential depth. Without learning, taking the best candidate of (27) for all transmitters at once is a parallel (Jacobi) MaPRIS step. Because the transmitters then move simultaneously without seeing each other's moves, this step raises the SER at medium CCI from 0.053 to 0.094. The learned stage avoids this. A related idea underlies [23], which unfolds a parallel algorithm, the proximal Jacobian alternating direction method of multipliers (ADMM), into a network with learned parameters for symbol-level precoding.

*Hybrid* (G+1). The independent bank provides the starting configuration of one sequential MaPRIS sweep, which trades the parallelism of the forward pass for $N$ dependent updates.

### G. DNN-MAPRIS AS THE INITIAL CONFIGURATION OF MAPRIS

The predicted configurations can also serve as initial configurations of MaPRIS itself. In this warm-started mode, the central unit evaluates a predictor and takes its configuration $\hat{\boldsymbol{p}}$, instead of the all-zero configuration, as the starting point of the asynchronous search of Section III-F. It then runs the search until a sweep changes no phase. Because the cost (14) never decreases during the search [1, Prop. 3], the result satisfies $J_{MaPRIS} \geq J_{MaPRIS}(\hat{\boldsymbol{p}})$. It is again a configuration that no change of a single transmit phase can improve. The warm start can thus only improve the predicted configuration in terms of the MaPRIS cost. It does not guarantee a larger cost than the search from the all-zero configuration, because the two searches can end in different local maxima. Keeping the better of the two guarantees it, at the price of a second search.

More generally, MaPRIS can be run from $L$ initial configurations, the predicted one and $L-1$ random ones, keeping the configuration with the largest $J_{MaPRIS}$. The selection uses only the channel matrix, like the search itself; a larger $J_{MaPRIS}$, however, does not imply fewer decision errors on every channel. The $L$ searches are independent and can run in parallel, but the total work grows with $L$. Unlike the joint-decision variants, the warm-started mode keeps the channel-dependent number of sweeps of MaPRIS. It is therefore not an alternative to the single pass on short coherence times but a way to obtain better configurations where a converged search fits into the coherence time.

## VI. COHERENCE-TIME ANALYSIS

Assumption A5 requires that channel acquisition, optimization and phase signaling be completed within the channel coherence time. This section makes the requirement quantitative. It identifies the operating region in which single-pass inference is useful and relates it to typical carrier frequencies and speeds. It also shows that the optimization delay matters even when the deadline is met, because the channel ages while the configuration is being computed.

### A. TIMING BUDGET AND OPERATING REGION

Let $T_c$ denote the coherence time of the channel, and let $\tau_{oh}$ collect the delays common to every optimizer. These are channel estimation and reporting (A1, A2), distribution of the transmit-phase indices (A3) and the initial receiver-phase signaling (A4). The time left for the phase optimization is

$$B_c = T_c - \tau_{oh}. \tag{28}$$

Let $\tau_{iter}(\mathbf{H})$ denote the run time of a converged iterative search, MiPIP or MaPRIS, on the channel $\mathbf{H}$, including candidate evaluations and stopping tests. Similarly, let $\tau_{DNN}$ denote the run time of one forward pass of DNN-MaPRIS, including input formation and output decoding. The configuration is available in time if

$$\tau_{iter}(\boldsymbol{H}) \leq B_c \quad or \quad \tau_{DNN} \leq B_c, \tag{29}$$

respectively. Because $\tau_{iter}(\mathbf{H})$ varies with the channel through the number of sweeps, the relevant figure of merit of an iterative search is its deadline-miss probability

$$P_{miss}(T_c) = Pr\{\tau_{iter}(\boldsymbol{H}) > T_c - \tau_{oh}\}, \tag{30}$$

whereas the forward pass executes the same sequence of operations for every channel. On dedicated hardware, $\tau_{DNN}$ is then essentially constant. On a general-purpose processor, it still fluctuates with the state of the platform (Section VII-F). Its deadline-miss probability is defined as in (30), with $\tau_{DNN}$ in place of $\tau_{iter}(\mathbf{H})$. Single-pass inference opens a new operating region exactly for the channels and coherence times that satisfy

$$\tau_{oh} + \tau_{DNN} \leq T_c < \tau_{oh} + \tau_{iter}(\boldsymbol{H}). \tag{31}$$

In this region, DNN-MaPRIS delivers a configuration within the coherence time and the converged search does not. For longer coherence times both meet the deadline, and for shorter ones neither does. Condition (31) is a feasibility statement that depends on the platform; it is not a measured mobility limit. A search truncated to meet the same deadline is also feasible, but its configurations are in general worse than those of the converged search. The fair comparison is therefore at equal latency (Sections VII-H and VIII).

Even when both computations meet the deadline, the optimization delay shortens the time during which the optimized phases can be used. If data are transmitted with the new configuration from the moment it is available until the end of the coherence interval, the usable fraction of the interval is

$$\eta = 1 - \frac{\tau_{oh} + \tau_{opt}}{T_c}, \tag{32}$$

with $\tau_{opt} = \tau_{iter}(\mathbf{H})$ or $\tau_{opt} = \tau_{DNN}$. A short optimization delay with little spread thus translates into a large and predictable fraction of the coherence interval for data.

## B. COHERENCE TIMES IN PRACTICE

For a terminal moving at speed $v$ with carrier frequency $f_c$, the maximum Doppler frequency is $f_D = v f_c / c$, where $c$ is the speed of light. A common rule of thumb for the coherence time is [44]

$$T_c \approx \frac{0.423}{f_D} = \frac{0.423\, c}{v\, f_c}. \tag{33}$$

Table III evaluates (33). At pedestrian speeds below 6 GHz, $T_c$ is tens of milliseconds, and the budget (28) is generous. At vehicular speeds it drops to one or two milliseconds at 2–3.5 GHz and to about 0.1–0.3 ms at 28 GHz. For comparison, a slot of 5G New Radio lasts 1 ms with a subcarrier spacing of 15 kHz and 0.125 ms with 120 kHz [45]. At 28 GHz and 120 km/h, the entire chain of channel acquisition, optimization and signaling must therefore fit into about one 120-kHz slot. In this regime, a search whose number of sequential updates is not known in advance is difficult to schedule. A computation with a fixed number of steps is then attractive.

TABLE III
COHERENCE TIME $T_c \approx 0.423/f_D$ FOR TYPICAL CARRIER FREQUENCIES AND SPEEDS.

| $f_c$ | 3 km/h | 60 km/h | 120 km/h | 300 km/h |
| --- | --- | --- | --- | --- |
| 2 GHz | 76 ms | 3.8 ms | 1.9 ms | 0.76 ms |
| 3.5 GHz | 44 ms | 2.2 ms | 1.1 ms | 0.44 ms |
| 28 GHz | 5.4 ms | 0.27 ms | 0.14 ms | 54 µs |

## C. CHANNEL AGING DURING THE OPTIMIZATION

Meeting the deadline is necessary but not sufficient. The configuration is computed from the channel observed at time $t_0$ but used later, when the channel has changed. Under the Clarke–Jakes model of isotropic scattering, the correlation between a channel coefficient and its value $\tau$ seconds later is [46]

$$\rho(\tau) = \frac{\mathbb{E}\{\boldsymbol{h}_{in}(t_0 + \tau)\, \boldsymbol{h}_{in}^{*}(t_0)\}}{\mathbb{E}\{|\boldsymbol{h}_{in}(t_0)|^2\}} = J_0(2\pi f_D \tau), \tag{34}$$

where $J_0$ is the Bessel function of the first kind of order zero. The normalized mean-square difference between the two values is $2(1 - \rho(\tau))$. For the surrogate-symbol framework, the delay is at least $\tau_{oh} + \tau_{opt}$ at the first symbol that uses the new configuration. At $f_c = 3.5$ GHz and $v = 120$ km/h ($f_D \approx 389$ Hz), a delay of 100 µs gives $\rho \approx 0.985$ and a normalized mean-square difference of about $-15$ dB. A delay of 500 µs gives $\rho \approx 0.66$ and about $-1.7$ dB. The channel on which the phases were optimized then has little in common with the channel on which they are used. The effective angles $\boldsymbol{\Xi}_i^{eff}$ depend on the phases of all channel coefficients. By Corollary 1, a rotation of $\kappa_i$ beyond $\pi/M$ turns the decisions of rx $i$ into systematic errors. The benefit of an optimized configuration therefore degrades with the optimization delay, and a short $\tau_{opt}$ improves performance even when the deadline is met.

## D. SEQUENTIAL DEPTH OF THE COMPUTATION

On parallel hardware, the latency of a computation is governed by its chain of dependent steps rather than by its operation count. In MiPIP and MaPRIS, each update of a transmit phase uses the CCI produced by all previous updates. A converged search therefore consists of $T(\mathbf{H})\, N$ dependent updates, each of which evaluates $K$ candidates and selects the best. The $K$ candidates can be evaluated in parallel, but the updates cannot. In DNN-MaPRIS, the chain of dependent steps is the feature stage followed by the layers in Table II, and it is fixed by the architecture. The $N$ networks run in parallel, and so do the operations within each layer. For $N = 8$ and $T$ sweeps, the iterative chain has $8T$ dependent updates, about 28 on average and up to 88 on the test channels of Section VII. The forward pass, in contrast, consists of the feature stage and three weighted layers. The joint-decision variants of Section V-F lengthen this chain by a fixed amount: $N$ network evaluations for the sequential bank, $R - 1$ further passes for the refinement stage and $N$ updates for the hybrid. The number of dependent updates grows linearly with $N$ and with the number of sweeps, whereas the depth of the networks need not grow with $N$. Whether this structural advantage yields a lower wall-clock latency depends on the platform, including input formation and data transfer, and must be measured there. Section VII-F reports measurements of a reference implementation on a CPU. They illustrate the effect of the decision time on the error rates but do not establish the latency of dedicated hardware.

## VII. SIMULATION RESULTS

### *A. SETUP*

We use the medium-CCI scenario of [1, Sec. VI]. The network has $N = 8$ pairs. Each tx sends QPSK symbols of unit magnitude with phase offset $\pi/4$, and the phases of the set $P$ (Section III-B) are

$$\varphi_k \in \{0, \pm\pi/4, \pm\pi/2, \pm 3\pi/4, \pi\}, \qquad k = 1, \ldots, K, \qquad K = 8. \tag{35}$$

The channel coefficients are $\boldsymbol{h}_{in} = b_{in}\boldsymbol{g}_{in}$, where the $\boldsymbol{g}_{in} \sim \mathcal{CN}(0,1)$ are independent Rayleigh-fading coefficients, $b_{ii} = 1$ for the own links and $b_{in} = b_2 = 10^{-E_2/10}$ for the interfering links $n \neq i$, with $E_2 = 7$, that is, $b_2 \approx 0.20$. The average CCI power at a receiver is $P_I = (N-1)b_2^2 \approx 0.28$, which corresponds to an average signal-to-interference ratio (SIR) of about 5.6 dB. The noise is $\mathcal{CN}(0, P_{noise})$ with $P_{noise} = \sqrt{2} \cdot 10^{-4}$, a signal-to-noise ratio (SNR) of about 38.5 dB, so the network is interference-limited. Bits are mapped to the QPSK symbols with Gray mapping, as in [1]. Going around the constellation, the four symbols carry the bit pairs 00, 01, 11 and 10, so that neighboring symbols differ in one bit. Section VII-C also reports, for the same decisions, the BERs of natural binary mapping (00, 01, 10, 11). The error rates are averaged over the 10,000 test channel realizations of Section V-D, which are used neither for training nor for validation. Each transmitter sends four independent QPSK symbols per realization, which gives 320,000 symbol decisions per scheme. The half-width of the 95% confidence interval of each SER is 1.96 times the standard deviation of its 10,000 per-channel values divided by $\sqrt{10{,}000}$. It is at most 0.003 at medium CCI and at most 0.004 in the two scenarios of Section VII-G, and that of each BER is at most 0.003. Because all schemes see the same channels, symbols and noise, two schemes are compared through their per-channel differences; Section VII-J gives these confidence intervals. The channels are static: each realization is held fixed while it is optimized and used, as in [1].

Section VII-G considers two further scenarios of [1]. In the high-CCI scenario, $E_2 = 4$, which gives $b_2 \approx 0.40$, $P_I \approx 1.11$ and an SIR of about $-0.5$ dB. In the blocked scenario, all own channels vanish ($b_{ii} = 0$), the receivers use $\theta_{ii} := 0$ (Section III-G), and $b_{in} = 10^{-0.1} \approx 0.79$. Because the noise is weak, the scale of the cross links does not affect the error rates in this case. For each scenario, separate training, validation and test sets of 60,000, 5,000 and 10,000 channel realizations are drawn. Networks with the architecture and the training settings of Section V are trained on them.

### *B. COMPARED SCHEMES*

Table IV lists the ten compared schemes. Schemes A and D check the simulator. Random transmit and receiver phases (A) should yield an SER of 0.75 and a BER of 0.5. Random transmit phases with matched receiver phases (D) are equivalent to the traditional receiver (E). Scheme B, which minimizes $J_{MaPRIS}$, is a deliberately adversarial control. SIGA (C) and the complex Hopfield neural network, CHNN (F), are the comparison optimizers of [1, Sec. VI], adapted from the shadow-cut [15] and Hopfield-energy [47] formulations, respectively. Both start from random phases. As in the simulations of [1], SIGA is run with its agreement test disabled. This test accepts a Hopfield update only if the cut-based clustering rule of [15] selects the same phase. Scheme C thus applies the asynchronous update rule of the CHNN to the Hermitian part $0.5(\boldsymbol{W} + \boldsymbol{W}^H)$ of the cross-link matrix $\boldsymbol{W} = \mathbf{H} - \text{diag}(\mathbf{H})$, whereas F uses $\boldsymbol{W}$ itself. G is the proposed DNN-MaPRIS and H is MaPRIS, its teacher. MiPIP (I) and the opposite of MaPRIS (B) use the same asynchronous search as H, from the same all-zero configuration, with their own costs. Scheme J stops H after its first sweep. It is the natural iterative competitor of a single forward pass: $N$ sequential updates, after which every transmitter has chosen its phase once. The two are nevertheless different computations. In one sweep, each transmitter sees the phases already updated by the transmitters before it, so the $N$ updates form a chain. In the forward pass, no network uses the output of another, and all $N$ decisions are made at once. All schemes except E use the surrogate-symbol transmitter and receiver with the same phase set.

TABLE IV
COMPARED SCHEMES.

| Label | Scheme | Label in [1] |
| --- | --- | --- |
| A | random transmit and receiver phases (simulator check) | A |
| B | opposite of MaPRIS: minimizes $J_{MaPRIS}$ | B |
| C | SIGA, shadow-cut optimizer [15] | D |
| D | random transmit phase, matched receiver phase (simulator check) | E |
| E | traditional receiver, no surrogate symbols | F |
| F | complex Hopfield neural network (CHNN) | G |
| G | DNN-MaPRIS (ISP, proposed) | – |
| H | MaPRIS [1], the teacher of G | I |
| I | MiPIP [1] | H |
| J | MaPRIS stopped after one sweep | – |

### *C. NETWORK-WIDE ERROR RATES*

**DNN-MaPRIS recovers about 80% of the gain of MaPRIS in a single forward pass.** Fig. 3 shows the network-average SER at medium CCI, and Table IX (Section VII-G) lists the SER and BER of every scheme. DNN-MaPRIS lowers the SER of the traditional receiver by more than a factor of three, from 0.177 to 0.053, and comes close to MiPIP and to MaPRIS stopped after one sweep. These two SER differences are small but statistically significant; in BER, the difference to MiPIP is not significant (Table XII). Apart from the iterative searches, DNN-MaPRIS is the only scheme that improves materially on the traditional receiver. SIGA and CHNN do not, because their cost functions, inherited from the shadow-cut and Hopfield-energy formulations, are not built around the effective angles that determine the detector input. The simulator checks behave as expected: random phases (A) give an SER of 0.75, random transmit phases with matched receiver phases (D) coincide with the traditional receiver, and the adversarial control B degrades the error rates, which confirms that the transmit phases control the sign of the interference support. With natural binary mapping, every BER is higher, but the ranking of the schemes is unchanged. Four further training runs with other random initializations give SERs of 0.051–0.053, so the result does not depend on a particular training run.

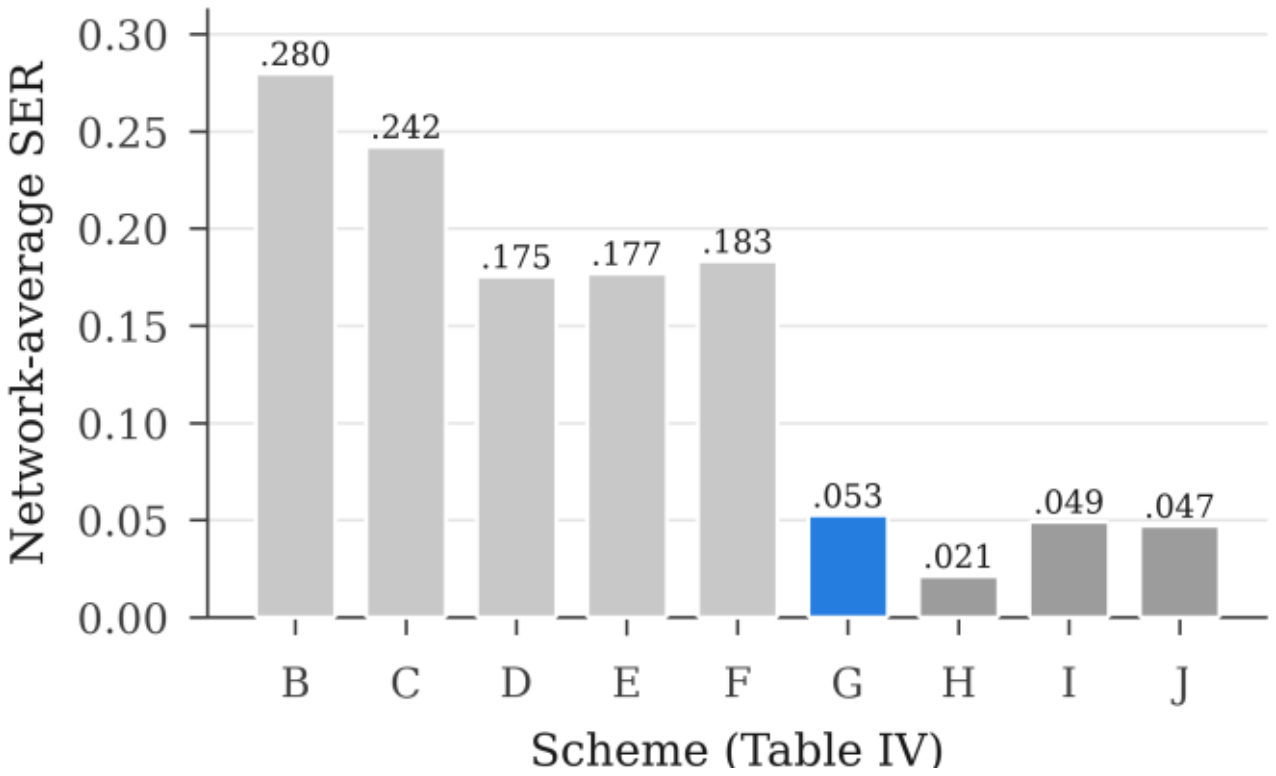

**FIGURE 3. Network-average SER of schemes B–J of Table IV on the 10,000 test channels (medium CCI, $N = 8$, $K = 8$). Scheme A gives 0.750.**

**DNN-MaPRIS and MaPRIS turn the interference into positive support, whereas MiPIP suppresses it.** Table V and Fig. 4 give the geometric reading of Section IV-C. Since the noise is weak, the SER is essentially the fraction of receiver–channel pairs whose effective gain lies outside the correct sector; for DNN-MaPRIS and MaPRIS, the last column of Table V equals one minus the SER to within 0.0001. DNN-MaPRIS moves almost all effective gains close to the positive real axis, as MaPRIS does, but with a heavier tail beyond $\pi/4$, so its mean effective angle lies between those of MaPRIS and of a random configuration. MiPIP reaches a similar SER by a different route: it leaves the effective angle random and shrinks the interference magnitude to less than half, so that $\kappa_i$ stays near $\alpha_{ii}$.

TABLE V
EFFECTIVE ANGLE, INTERFERENCE MAGNITUDE, INTERFERENCE SUPPORT AND NOISE-FREE DECISIONS (TEST CHANNELS, AVERAGES OVER RECEIVERS AND CHANNELS).

| Scheme | $\lvert\boldsymbol{\Xi}_i^{eff}\rvert$ | $\lvert\boldsymbol{I}_i^{sur}\rvert$ | $\beta_i$ | (20) **holds** |
| --- | --- | --- | --- | --- |
| D: random tx, matched rx | 89.9° | 0.468 | 0.000 | 82.46% |
| G: DNN-MaPRIS | 51.2° | 0.488 | 0.298 | 94.75% |
| H: MaPRIS | 27.4° | 0.450 | 0.359 | 97.89% |
| I: MiPIP | 89.7° | 0.200 | 0.001 | 95.11% |
| J: MaPRIS, one sweep | 39.4° | 0.467 | 0.308 | 95.26% |

$\beta_i = |\boldsymbol{I}_i^{sur}|\cos\boldsymbol{\Xi}_i^{eff}$ is the interference support (10). The last column is the fraction of receiver–channel pairs that satisfy the noise-free detection condition (20).

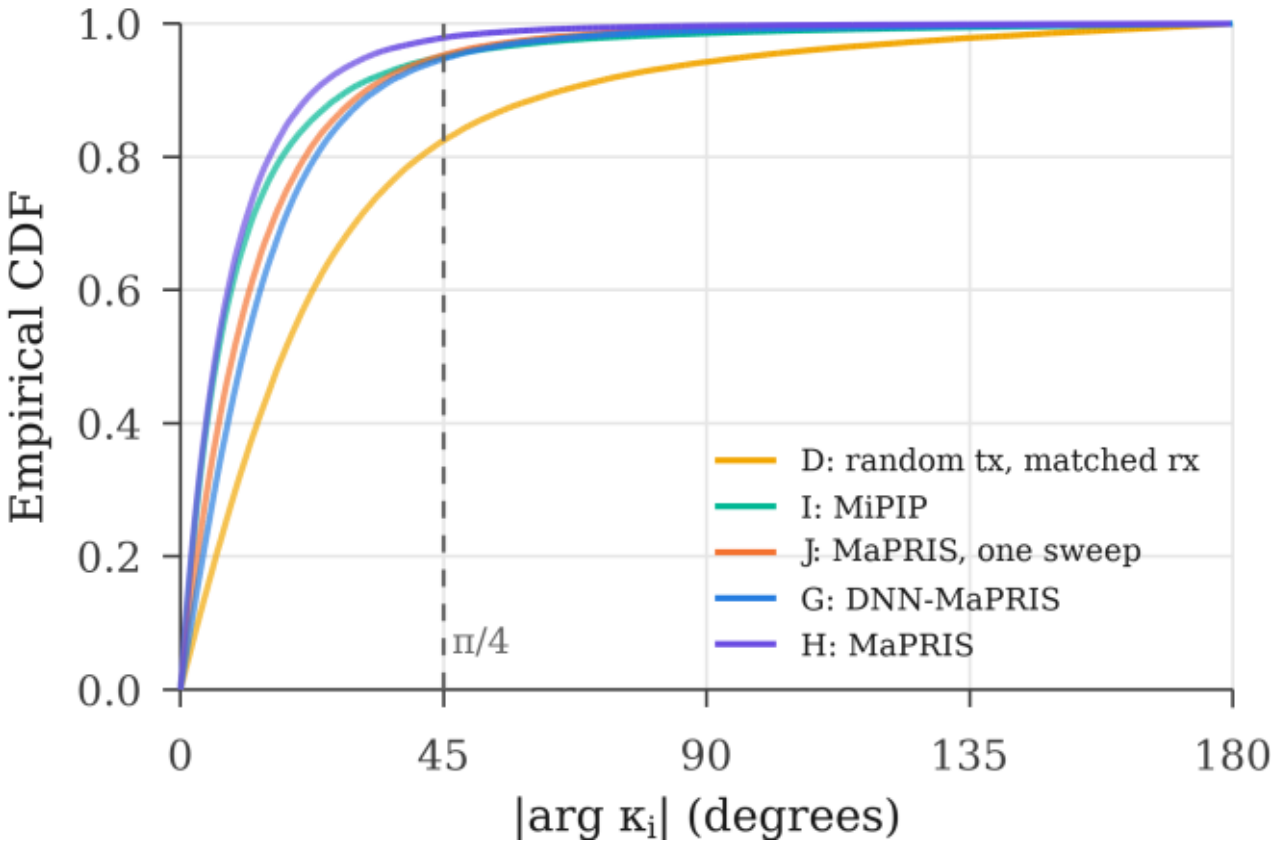

**FIGURE 4. Empirical distribution of $|\arg\kappa_i|$ over all test channels and receivers. Noise-free decisions are correct to the left of the dashed line $\pi/4$ (Corollary 1).**

### D. PER-RECEIVER ERROR RATES

**No receiver is worse off with DNN-MaPRIS, but the last receivers gain less.** Fig. 5 breaks the SER down by receiver. With DNN-MaPRIS, receivers 1–6 have similar error rates, whereas receivers 7 and 8 have higher ones. The teacher is not symmetric either: MaPRIS updates the transmitters in the fixed order $1, \ldots, N$, and its SER rises slowly from rx 1 to rx 8, while the truncated search J shows the opposite trend. The predictor amplifies this asymmetry of its teacher. A teacher with a symmetric update rule, for example a randomized order, is a natural remedy.

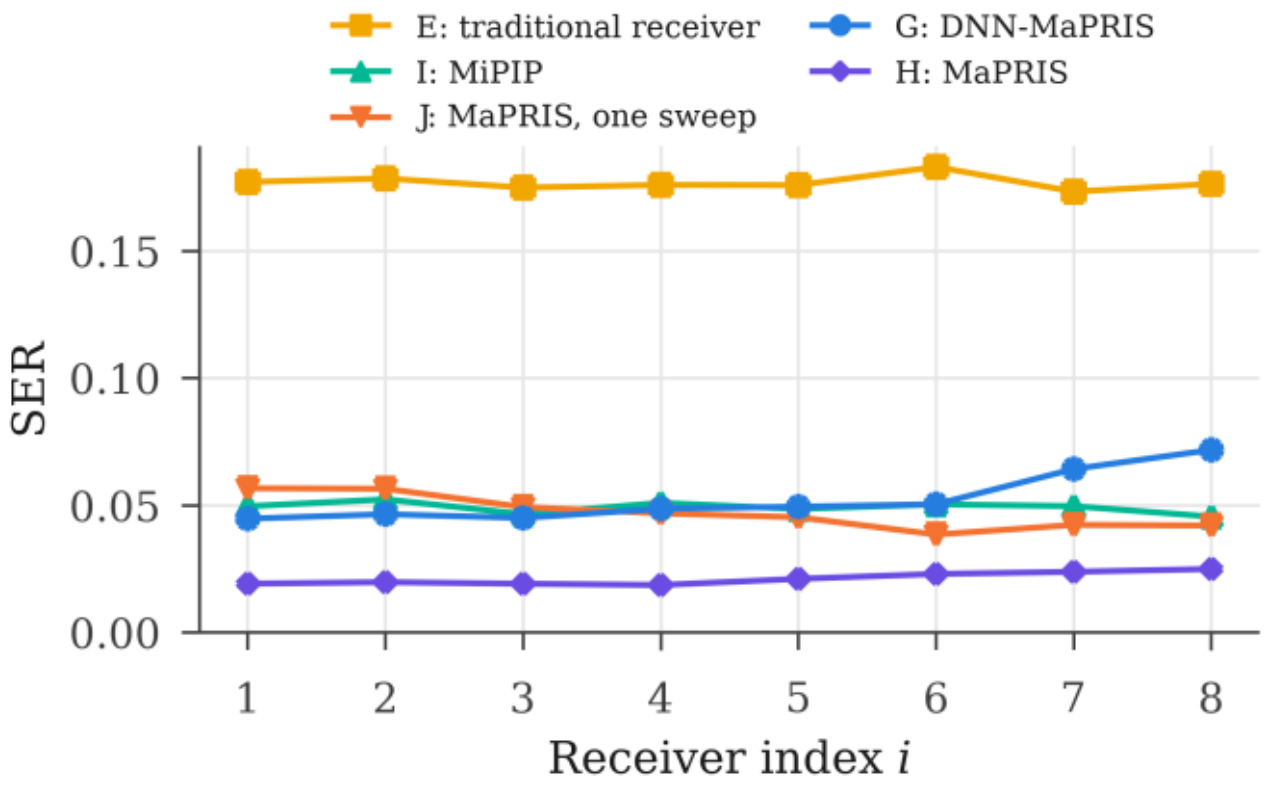

**FIGURE 5. SER of each receiver for schemes E, G, H, I and J of Table IV.**

## *E. GAP TO THE TEACHER AND ABLATION*

**A predicted configuration does not have to equal the label; it only has to keep each effective gain inside its correct sector.** Table VI lists, for each transmitter, the fraction of channels in which its network predicts the label. This accuracy is only 38% on average, and the complete configuration matches the label in only 0.2% of the channels, also when a common rotation (Proposition 1) is allowed. Yet the SER of DNN-MaPRIS is only about 0.03 above that of the teacher, because many configurations place every $\kappa_i$ in its correct sector (Section IV-C). The networks do not overfit, since the accuracies on the training, validation and test channels are close. They also clearly beat a trivial reference that always predicts the most frequent training label of each transmitter (38% against 28%), so they do extract information from the channel matrix. The reference is weak for tx 1, whose labels are uniform, and strong for tx 8, whose label is the initial phase of MaPRIS in 42% of the training channels. The same observation is why the checkpoint is selected by the noise-free validation SER rather than by the loss (Section V-D).

TABLE VI
ACCURACY OF THE NETWORKS OF DNN-MAPRIS WITH RESPECT TO THE MAPRIS LABELS (MEDIUM CCI, %).

| Tx | Training | Validation | Test | Most frequent label |
| --- | --- | --- | --- | --- |
| 1 | 37.7 | 36.3 | 36.7 | 12.5 |
| 2 | 37.4 | 36.8 | 36.7 | 17.7 |
| 3 | 37.1 | 36.6 | 36.2 | 22.2 |
| 4 | 37.0 | 37.3 | 35.7 | 26.2 |
| 5 | 37.7 | 37.7 | 35.8 | 29.8 |
| 6 | 38.7 | 38.6 | 37.8 | 34.6 |
| 7 | 41.2 | 40.1 | 39.5 | 38.6 |
| 8 | 43.6 | 44.2 | 42.6 | 42.8 |
| Mean | 38.8 | 38.4 | 37.6 | 28.0 |

Fraction of channels in which network $i$ predicts the label of tx $i$; training, validation and test sets of 60,000, 5,000 and 10,000 channels. Last column: a reference that always predicts, for each transmitter, its most frequent label in the training set, evaluated on the test channels. Random guessing gives 12.5%.

**The input representation matters far more than the size of the networks or the strength of the teacher.** Table VII isolates the design choices; all variants are trained on the same 60,000 channels and tested on the same 10,000 channels.

TABLE VII
ABLATION OF DNN-MAPRIS (TEST SER/BER, MEDIUM CCI, GRAY MAPPING).

| Variant | Teacher | SER / BER |
| --- | --- | --- |
| MLP 16-16, features (25) (proposed) | MaPRIS, zero start | 0.053 / 0.028 |
| MLP 64-64, features | MaPRIS, zero start | 0.053 / 0.028 |
| MLP 128-128, features | MaPRIS, zero start | 0.054 / 0.029 |
| MLP 16-16, features | best of 20 runs, canonical | 0.087 / 0.047 |
| MLP 64-64, features | best of 20 runs, canonical | 0.090 / 0.049 |
| CNN + attention, image Re/Im of $e^{-j\theta_{ii}}\boldsymbol{h}_{in}$ | MaPRIS, zero start | 0.074 / 0.040 |
| CNN + attention, image $(\alpha_{in}, \theta_{in})$ | MaPRIS, zero start | 0.161 / 0.089 |
| CNN + attention, image $(\alpha_{in}, \theta_{in})$ | best of 20 runs, canonical | 0.162 / 0.090 |
| *Reference:* teacher itself | MaPRIS, zero start | 0.021 / 0.011 |
| *Reference:* teacher itself | best of 20 runs | 0.002 / 0.001 |

MLP $a$-$b$: fully connected DNN (multilayer perceptron) with hidden layers of $a$ and $b$ units (Section V-C). CNN + attention: convolutional neural network with two $3 \times 3$ convolutional blocks with 32 and 64 filters, batch normalization and max pooling, a self-attention layer with eight heads and 64 key channels on the flattened feature map, and a $K$-class output. It has 87,336 parameters per network and is trained with stochastic gradient descent with momentum for 25–100 epochs.

*Network size.* Wider networks do not lower the error rates. With 64 or 128 units per hidden layer, the validation SER reaches its minimum after 15–30 epochs and then rises, while the training loss keeps falling. Within the training settings tested, the gap to the teacher is therefore not a matter of capacity. A plausible limit is the structure of the predictor itself: each network decides without knowing the phases decided by the others, whereas the label of tx $i$ is good only jointly with them (Section IV-D). Section VII-H confirms this explanation.

*Strength of the teacher.* A teacher that keeps the best of 20 MaPRIS runs is an order of magnitude better, but networks trained on its labels are worse than those trained on the single search from the all-zero configuration. A plausible explanation is that the best of 20 local maxima is a much less regular function of the channel, and therefore harder to learn. In this experiment, the learnability of the teacher mattered more than its quality.

*Input representation.* A convolutional network with an attention stage on the amplitude/phase image of $\mathbf{H}$ barely improves on the traditional receiver, with either teacher and with 87,336 parameters per network. The same network on the rotated coefficients $e^{-j\theta_{ii}}\boldsymbol{h}_{in}$ is much better, and the small fully connected network on the features (25), with 1,592 parameters, is better still. Expressing each row in the frame of its own link, which removes the invariances identified in (24), is thus the decisive step.

## *F. DECISION TIME AND CHANNEL AGING*

**The forward pass is 3.6 times faster than one MaPRIS sweep and 12 times faster than converged MaPRIS.** To illustrate the timing argument of Section VI, we measured the decision time of the schemes that improve on the traditional receiver. Each scheme was implemented for a single channel matrix in NumPy, without batching, and run in one Python process on a four-core cloud CPU (Python 3.13, NumPy 2.5). After 20 warm-up calls, each scheme was timed with a high-resolution wall-clock timer on 200 test channels, one call per channel. The time of DNN-MaPRIS includes the feature stage and the decoding of the phase indices. Table VIII lists the results. Compared with Table III, the median time of converged MaPRIS in this implementation already exceeds the coherence time at 3.5 GHz and 300 km/h, whereas the forward pass uses less than a tenth of it. Every sequential update carries a fixed interpreter overhead here, so the measured times follow the sequential depth of Section VI-D more closely than the operation counts of Section V-E. On dedicated hardware, all times would be much shorter, and their ratios could differ.

TABLE VIII
SINGLE-CHANNEL CPU DECISION TIME (REFERENCE IMPLEMENTATION, 200 TEST CHANNELS).

| Scheme | Median (ms) | 95th percentile (ms) |
| --- | --- | --- |
| G: DNN-MaPRIS | 0.040 | 0.083 |
| J: MaPRIS, one sweep | 0.144 | 0.189 |
| I: MiPIP | 0.193 | 0.316 |
| H: MaPRIS | 0.481 | 0.897 |

For the aging experiment, let $\mathbf{H}$ be a test channel and $\mathbf{H}'$ an independent matrix with the same distribution. The phases that a scheme computes from $\mathbf{H}$ are applied to the channel

$$\boldsymbol{H}_\tau = \rho\, \boldsymbol{H} + \sqrt{1 - \rho^2}\, \boldsymbol{H}', \qquad \rho = J_0(2\pi f_D \tau), \tag{36}$$

where $\tau$ is the median decision time of the scheme in Table VIII and $\rho$ follows the Clarke–Jakes correlation (34). Each receiver compensates the phase of its current own link, and $\mathbf{H}'$, the data symbols and the noise are common to all schemes. No other delay is included, that is, $\tau_{oh} = 0$ in (28). The model captures the aging of the channel during the decision, not a continuous mobile trajectory. The traditional receiver needs no optimization and is unaffected.

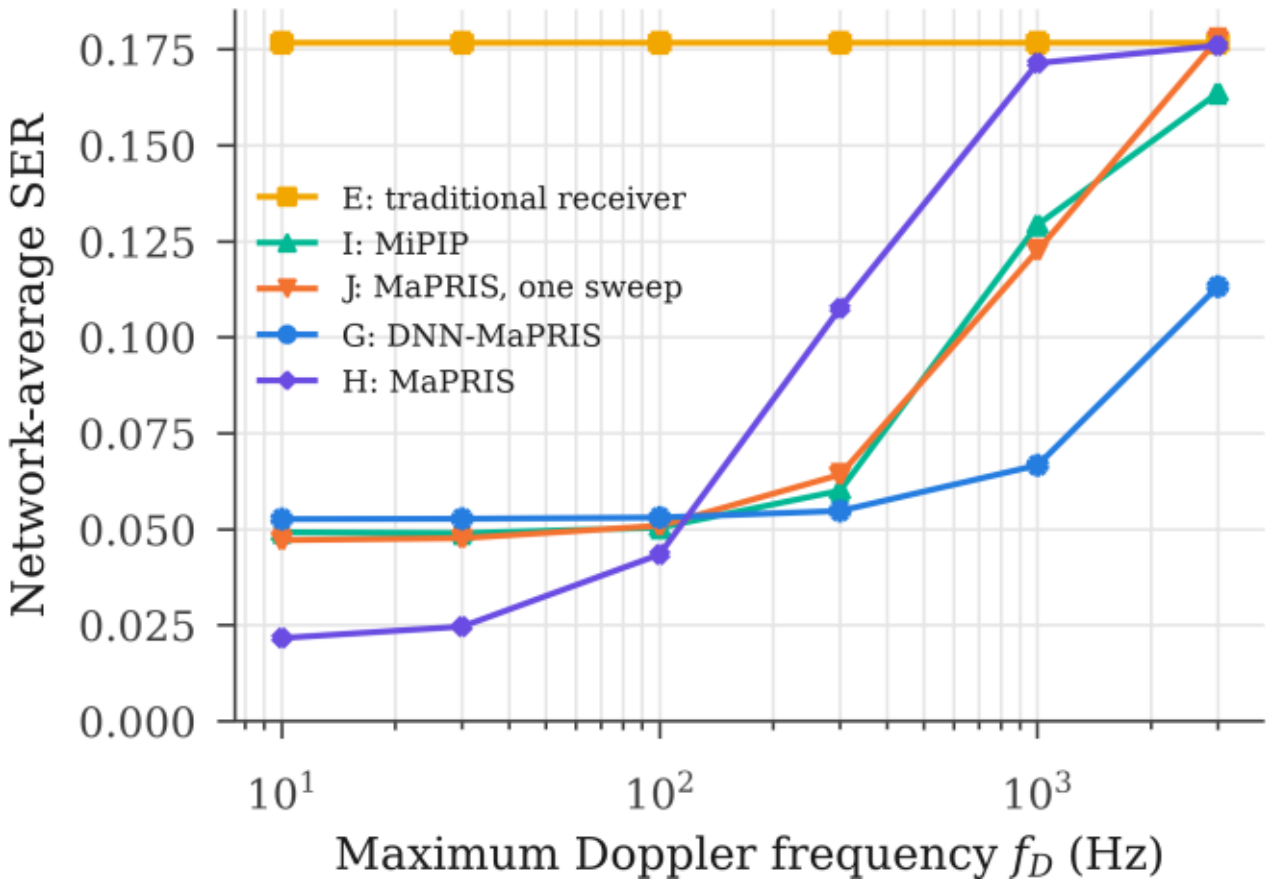

**FIGURE 6. Network-average SER when the phases are applied to a channel that has aged during the measured decision time of each scheme (Table VIII), as a function of the maximum Doppler frequency $f_D$. At $f_D = 0$, the values are those of Fig. 3.**

**When the channel changes quickly, making fast decisions is more important than the teacher's better static performance.** Fig. 6 shows that up to 30 Hz the error rates are those of the static channel. Converged MaPRIS degrades first, because it takes longest: at 300 Hz, which corresponds to about 90 km/h at 3.5 GHz, the correlation (34) over its decision time has dropped to 0.80, against 0.999 for DNN-MaPRIS. From 300 Hz on, DNN-MaPRIS has the lowest SER of the schemes in Table VIII, and at 1 kHz its SER is about half that of the best iterative search (0.067 against 0.12–0.17; the BERs follow the same pattern). Only the sequential bank of Section VII-H is lower at 300 Hz. These numbers depend on the measured times of one implementation and on the absence of other delays; with a common overhead $\tau_{oh}$, all schemes age further, and the comparison must be repeated on the target platform (Section VIII).

## *G. OTHER INTERFERENCE LEVELS AND BLOCKED OWN CHANNELS*

Table IX extends the comparison to high CCI and to blocked own channels. In each scenario, G denotes the networks trained on channels of that scenario, and $\mathrm{G}'$ the networks trained at medium CCI and applied without retraining. The decision times of Section VII-F carry over: in all three scenarios, MaPRIS and MiPIP need 3.5 sweeps on average.

TABLE IX
NETWORK-AVERAGE SER / BER IN THE THREE SCENARIOS (10,000 TEST CHANNELS EACH, GRAY MAPPING).

| Scheme | Medium CCI | High CCI | Blocked |
|---|---|---|---|
| A: random tx and rx phases | 0.750 / 0.500 | 0.751 / 0.501 | 0.749 / 0.499 |
| B: opposite of MaPRIS | 0.280 / 0.180 | 0.584 / 0.403 | 0.991 / 0.909 |
| C: SIGA | 0.242 / 0.137 | 0.457 / 0.269 | 0.421 / 0.314 |
| D: random tx, matched rx | 0.175 / 0.098 | 0.384 / 0.223 | 0.749 / 0.499 |
| E: traditional receiver | 0.177 / 0.099 | 0.382 / 0.221 | 0.753 / 0.501 |
| F: CHNN | 0.183 / 0.103 | 0.389 / 0.227 | 0.553 / 0.387 |
| G: DNN-MaPRIS | 0.053 / 0.028 | 0.133 / 0.072 | 0.434 / 0.253 |
| G′: DNN-MaPRIS trained at medium CCI | 0.053 / 0.028 | 0.132 / 0.071 | 0.437 / 0.254 |
| H: MaPRIS | 0.021 / 0.011 | 0.049 / 0.026 | 0.174 / 0.092 |
| I: MiPIP | 0.049 / 0.027 | 0.144 / 0.081 | 0.751 / 0.500 |
| J: MaPRIS, one sweep | 0.047 / 0.025 | 0.108 / 0.058 | 0.329 / 0.177 |
| *Reference:* MaPRIS, best of 20 runs | 0.002 / 0.001 | 0.006 / 0.003 | 0.049 / 0.025 |

Medium CCI: SIR 5.6 dB; high CCI: SIR $-0.5$ dB; blocked: $\boldsymbol{h}_{ii} = 0$ for all $i$. In each scenario, G is trained on channels of that scenario; at medium CCI, G′ and G are the same networks.

*High CCI.* **One trained network serves all interference levels, and it still recovers about three quarters of the gain of MaPRIS.** At an SIR of $-0.5$ dB, DNN-MaPRIS now outperforms MiPIP significantly (Table XII) but remains behind MaPRIS stopped after one sweep. The networks trained at high and at medium CCI give the same error rates, as the invariance of Section V-B predicts: neither the features nor the labels depend on the interference level. Five training runs give SERs of 0.133–0.134.

*Blocked own channels.* **Without own links, the interference alone delivers the correct symbol at 57% of the receiver–channel pairs, but the gap to MaPRIS is larger.** The traditional receiver and MiPIP decide at random. DNN-MaPRIS recovers only about 55% of the SER gain of MaPRIS and is outperformed by MaPRIS stopped after one sweep. The reason is Corollary 1: without an own link, a decision is correct only if $\left|\boldsymbol{\Xi}_i^{eff}\right| < \pi/4$, whereas with an own link the amplitude $\alpha_{ii}$ absorbs part of the angular error, so every imitation error turns more directly into a decision error. SIGA has a slightly lower SER than DNN-MaPRIS but a higher BER, because about half of its symbol errors, against 16% for DNN-MaPRIS, fall on the opposite symbol, which differs in both bits. The networks trained at medium CCI work here as well, and five training runs give SERs of 0.433–0.439. Section VII-H shows how far joint decisions narrow the gap.

*Channel aging.* **In the harder scenarios, the advantage of the short decision time appears at higher Doppler frequencies.** At 1 kHz, DNN-MaPRIS again has the lowest SER of the schemes in Table VIII: 0.153 against 0.244–0.365 for the iterative searches at high CCI, and 0.442 against 0.496–0.816 with blocked own channels; the same holds at 3 kHz. At 300 Hz, however, MaPRIS stopped after one sweep is still better (0.132 against 0.136 at high CCI, 0.366 against 0.435 with blocked own channels), and with blocked own channels DNN-MaPRIS is only level with converged MaPRIS. The larger static gap to the teacher thus needs a faster-varying channel to be outweighed. With blocked own channels at 1 kHz, the correlation over the decision time of converged MaPRIS is even negative, and its aged phases are worse than random phases.

### *H. JOINT-DECISION VARIANTS*

**Coupling the decisions closes most of the gap to the teacher.** Table X compares the variants of Section V-F in the three scenarios, on the same test channels, symbols and noise as Table IX. The sequential bank and the refinement stage both lower the SER of the independent bank considerably, and with four refinement passes DNN-MaPRIS is better than MaPRIS stopped after one sweep in all three scenarios; further passes converge to about 0.029 at medium CCI. **The coupled variants do not imitate the teacher more closely; they choose configurations that fit together.** Their accuracy with respect to the labels changes little (39% for G-4 against 38% for G), while their error rates fall. Training with three random initializations gives SERs of 0.038–0.039 for G-2 and 0.035–0.036 for G-seq at medium CCI. The hybrid G+1 is the most accurate variant; running MaPRIS from a predicted configuration until it converges even improves on the teacher (Section VII-I).

TABLE X
JOINT-DECISION VARIANTS: NETWORK-AVERAGE SER / BER (10,000 TEST CHANNELS PER SCENARIO, GRAY MAPPING).

| Variant | Medium CCI | High CCI | Blocked |
|---|---|---|---|
| G: independent bank (1 pass) | 0.053 / 0.028 | 0.133 / 0.072 | 0.434 / 0.253 |
| G-seq: sequential bank | 0.035 / 0.019 | 0.093 / 0.050 | 0.335 / 0.194 |
| G-2: refinement, 2 passes | 0.039 / 0.021 | 0.098 / 0.052 | 0.358 / 0.201 |
| G-4: refinement, 4 passes | 0.031 / 0.016 | 0.078 / 0.041 | 0.303 / 0.166 |
| G+1: G and one MaPRIS sweep | 0.028 / 0.015 | 0.066 / 0.035 | 0.241 / 0.126 |
| J: MaPRIS, one sweep | 0.047 / 0.025 | 0.108 / 0.058 | 0.329 / 0.177 |
| H: MaPRIS (teacher) | 0.021 / 0.011 | 0.049 / 0.026 | 0.174 / 0.092 |

G-seq and the refinement stage are trained separately for each scenario, with the settings of Section V-D.

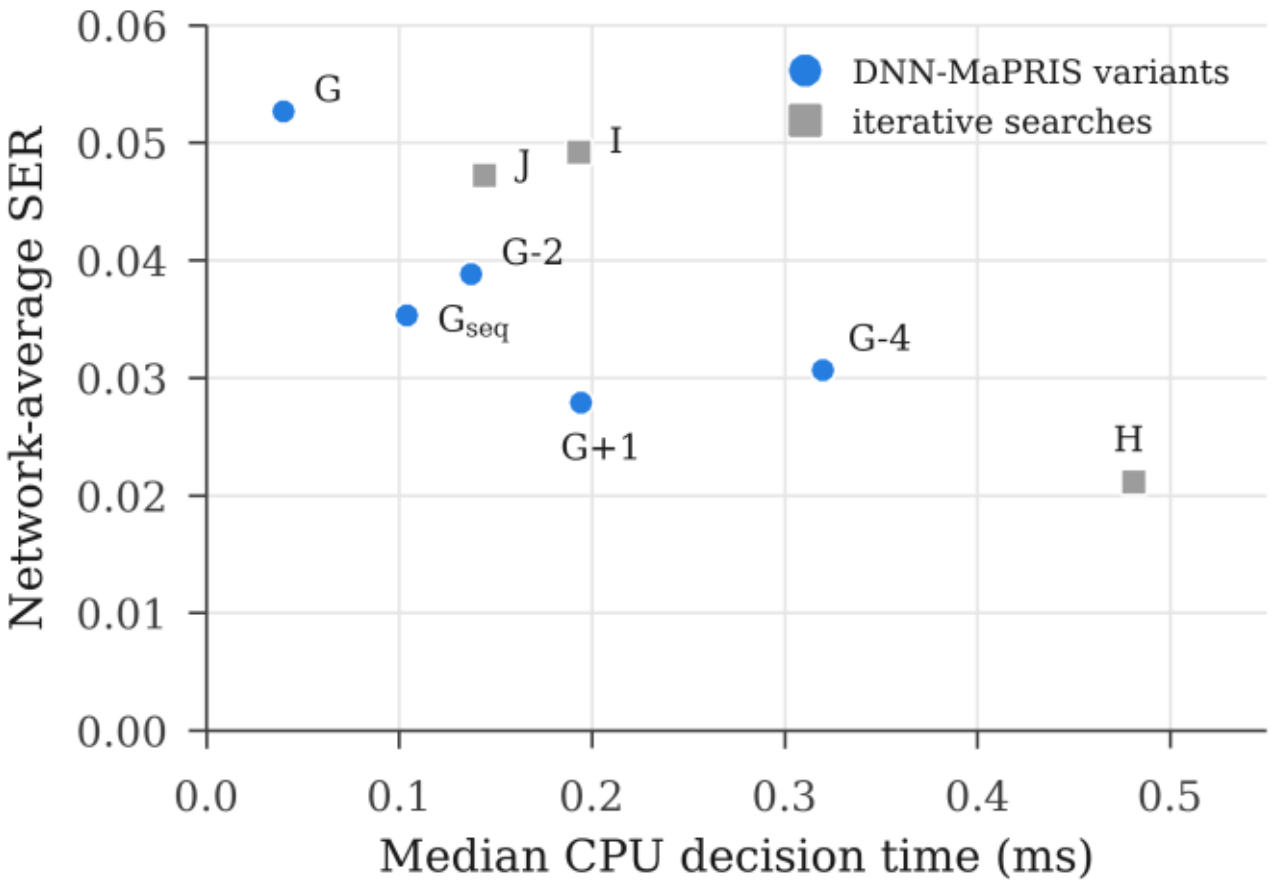

**FIGURE 7. Network-average SER at medium CCI versus the median single-channel CPU decision time of the reference implementation, for**

**the DNN-MaPRIS variants and the iterative searches (G, I, J and H: Table VIII; joint-decision variants: separate run, Section VII-H).**

**The variants occupy different points of the trade-off between quality and decision time** (Fig. 7). They were timed in a separate run of the same implementation and protocol, in which G took 0.034 ms and one MaPRIS sweep 0.147 ms, against 0.040 ms and 0.144 ms in Table VIII; such run-to-run differences do not change the orderings. The sequential bank is both faster and more accurate than one MaPRIS sweep, and G+1 reaches an SER of 0.028 in less than half the time of converged MaPRIS. The refinement stage evaluates all $NK$ candidates of (27) in each pass, which a single CPU core executes serially, so four passes are slower than G+1 here; on parallel hardware, its depth is only four passes. Under the aging model of Section VII-F, the sequential bank has the lowest SER of all schemes at 300 Hz (0.047), and the single pass G remains the best at 1 kHz and above.

### *I. DNN-MAPRIS AS THE INITIAL CONFIGURATION OF MAPRIS*

**Started from a predicted configuration, MaPRIS ends in better local maxima than from the all-zero configuration, with fewer phase changes.** Table XI and Fig. 8 evaluate the warm-started mode of Section V-G. Started from the sequential bank G-seq, the converged search has an SER 35%, 31% and 18% lower than the teacher in the three scenarios, and the BERs fall in the same proportion. At medium CCI, it needs 4.6 phase changes on average instead of 8.8, and in 2.6% of the channels the predicted configuration is already a local maximum. The end point does not simply follow the quality of the start: G-4 is a better initial configuration than G-seq (Table X) but leads to a worse end point. The gain is an average over channels. The search from G-seq ends with a larger $J_{MaPRIS}$ than the search from the all-zero configuration in 52% of the channels and with a smaller one in 36%.

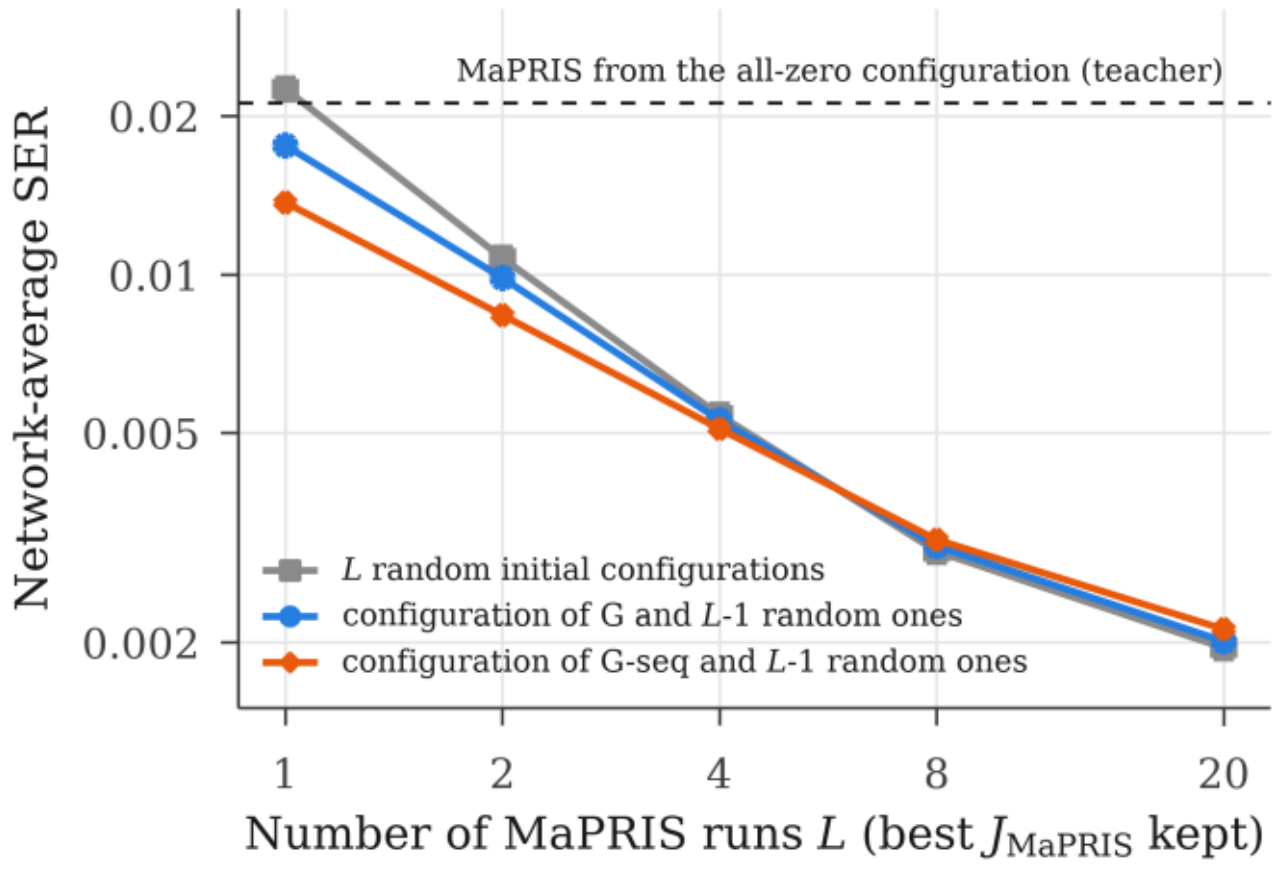

**FIGURE 8. Network-average SER at medium CCI of the best of $L$ converged MaPRIS searches, selected by $J_{MaPRIS}$, from $L$ random initial configurations or from the configuration of a predictor and $L-1$ random ones.**

TABLE XI
CONVERGED MAPRIS STARTED FROM DIFFERENT INITIAL CONFIGURATIONS: NETWORK-AVERAGE SER (10,000 TEST CHANNELS PER SCENARIO) AND MEAN NUMBER OF SWEEPS AT MEDIUM CCI, SUMMED OVER THE SEARCHES.

| Initial configuration(s) | Medium CCI | High CCI | Blocked | Sweeps |
|---|---|---|---|---|
| all-zero (teacher, H) | 0.0212 | 0.0492 | 0.1745 | 3.5 |
| G | 0.0176 | 0.0415 | 0.1608 | 3.0 |
| G-4 | 0.0153 | 0.0364 | 0.1489 | 2.7 |
| G-seq | 0.0137 | 0.0339 | 0.1429 | 2.8 |
| all-zero and G | 0.0112 | 0.0275 | 0.1274 | 6.5 |
| 2 random | 0.0108 | 0.0261 | 0.1209 | 7.0 |
| G-seq and 1 random | 0.0084 | 0.0216 | 0.1086 | 6.2 |
| 4 random | 0.0054 | 0.0144 | 0.0859 | 14.0 |
| G-seq and 3 random | 0.0051 | 0.0129 | 0.0822 | 13.2 |
| *Reference:* 20 random | 0.0020 | 0.0060 | 0.0479 | 69.7 |

Each search runs until a sweep changes no phase; sweeps include the final sweep without a change. With several initial configurations, the configuration with the largest $J_{MaPRIS}$ is kept. The BERs (Gray mapping) are 0.50 to 0.53 times the SERs in every row.

**A learned initial configuration helps most when only a few searches fit into the time budget.** Fig. 8 compares $L$ searches from random initial configurations with $L$ searches of which one starts from G-seq. With two searches at medium CCI, the predicted start lowers the SER by 22%. With four searches, the difference is no longer significant, and with eight it vanishes: with many searches, the diversity of the initial configurations matters more than the quality of any one of them. For the same reason, drawing the other initial configurations from the softmax outputs (21) of G instead of uniformly at random does not help. In the two harder scenarios, the advantage persists up to four searches (Table XII).

In a separate timing run, the warm-started search from G-seq, including the predictor, has an 11% longer median time than the search of the teacher, because the predictor costs somewhat more than the shorter search saves. Its 95th percentile, however, falls from 0.78 ms to 0.71 ms, because the longest searches become shorter. The warm-started mode therefore improves the configuration at a small extra cost wherever converged MaPRIS is used.

### *J. STATISTICAL SIGNIFICANCE OF THE COMPARISONS*

**Nearly all differences stated in this section are statistically significant.** All schemes are evaluated on the same channels, symbols and noise, so two schemes can be compared channel by channel. For the comparisons of Sections VII-C to VII-I, Table XII lists the mean of the per-channel difference of the SER and the half-width of its 95% confidence interval, 1.96 times the standard deviation of the 10,000 per-channel differences divided by $\sqrt{10{,}000}$. The errors at the receivers of one channel are correlated, whereas the channels are independent, and the per-channel differences respect this. A difference is significant at the 95% level if its interval excludes zero; the intervals are individual intervals, not adjusted for the number of comparisons.

TABLE XII
PAIRED PER-CHANNEL DIFFERENCES OF THE SER, IN UNITS OF $10^{-3}$ (MEAN ± HALF-WIDTH OF THE 95% CONFIDENCE INTERVAL, 10,000 TEST CHANNELS PER SCENARIO).

| Comparison | Medium CCI | High CCI | Blocked |
|---|---|---|---|
| G − I | +3.4 ± 1.9 | −10.9 ± 3.0 | −316.9 ± 4.5 |
| G − J | +5.4 ± 1.8 | +25.5 ± 2.6 | +105.7 ± 3.8 |
| G-seq − G | −17.2 ± 1.7 | −40.4 ± 2.5 | −98.9 ± 3.7 |
| G-4 − G | −21.9 ± 1.4 | −55.9 ± 2.2 | −131.6 ± 3.5 |
| G-seq − J | −11.8 ± 1.7 | −14.9 ± 2.4 | +6.7 ± 3.6 |
| G-4 − J | −16.5 ± 1.6 | −30.4 ± 2.3 | −26.0 ± 3.7 |
| G+1 − G-4 | −2.7 ± 1.3 | −11.6 ± 1.9 | −61.7 ± 3.3 |
| MaPRIS from G − H | −3.6 ± 1.1 | −7.7 ± 1.7 | −13.7 ± 3.0 |
| MaPRIS from G-seq − H | −7.5 ± 1.1 | −15.3 ± 1.7 | −31.5 ± 3.0 |
| MaPRIS from G-seq − MaPRIS from G-4 | −1.6 ± 1.0 | −2.5 ± 1.5 | −6.0 ± 2.7 |
| Best of 2: G-seq and 1 random − 2 random | −2.4 ± 0.9 | −4.5 ± 1.3 | −12.2 ± 2.6 |
| Best of 4: G-seq and 3 random − 4 random | −0.3 ± 0.6 | −1.5 ± 0.9 | −3.7 ± 2.0 |
| Best of 8: G-seq and 7 random − 8 random | +0.2 ± 0.5 | +0.2 ± 0.7 | −1.6 ± 1.5 |
| Aged, 300 Hz: G − I | −5.3 ± 2.0 | −39.0 ± 3.2 | −317.5 ± 4.5 |
| Aged, 300 Hz: G − J | −9.4 ± 1.9 | +3.5 ± 2.7 | +69.1 ± 3.9 |
| Aged, 300 Hz: G − H | −52.8 ± 2.4 | −77.3 ± 3.4 | +2.2 ± 4.5 |
| Aged, 1 kHz: G − J | −56.0 ± 2.5 | −91.0 ± 3.3 | −53.8 ± 4.2 |

A negative value means that the first scheme has the lower SER. Labels as in Table IV, Table X and Table XI. “MaPRIS from X” is the converged search started from the configuration of X, and “best of $L$” keeps the search with the largest $J_{MaPRIS}$ (Section VII-I). Aged: the phases are applied to the channel aged during the measured decision time of Table VIII (Sections VII-F and VII-G). The BER differences have the same sign and significance in every cell, with two exceptions. These are G − I at medium CCI (BER $+0.7 \pm 1.1$) and the aged G − H at 300 Hz with blocked own channels (BER $+6.7 \pm 2.8$).

Three exceptions qualify the text. At medium CCI, the BER of DNN-MaPRIS does not differ significantly from that of MiPIP, and among four or eight searches a learned initial configuration no longer makes a significant difference. With blocked own channels, the sequential bank is slightly but significantly worse than MaPRIS stopped after one sweep, whereas four refinement passes are better. On aged channels at 300 Hz, MaPRIS stopped after one sweep remains significantly better than DNN-MaPRIS in the two harder scenarios, and with blocked own channels DNN-MaPRIS and converged MaPRIS do not differ significantly in SER.

## VIII. DISCUSSION AND LIMITATIONS

*Blocked own channels.* Section VII-G shows that DNN-MaPRIS recovers the symbols through the interference alone when every own channel is blocked, but with a large gap to MaPRIS. The joint-decision variants of Section VII-H narrow this gap (0.303 with four passes against 0.174 for MaPRIS). In this regime, noise-free detection requires $\left|\boldsymbol{\Xi}_i^{eff}\right| < \pi/M$ (Corollary 1), with no margin from an own link. The predictor would therefore benefit most from objectives defined on the effective angles and from joint decisions.

*Joint decisions.* Section VII-H shows that coupling the decisions reduces the error rates substantially, and that the best variant depends on the platform. Other couplings are possible, for example a refinement stage that scores only a few candidates per transmitter, or graph neural networks that exchange messages between the transmitters (see below). Both would reduce the work per pass. Section VII-I shows that the predictors are also good initial configurations for MaPRIS itself. A predictor trained to produce good starting points, rather than to imitate the end point of the teacher, is a natural extension.

*Network size and symmetries.* The feature vector (25) and the per-transmitter networks fix $N$. They also ignore the fact that relabeling the pairs permutes the rows and the columns of $\mathbf{H}$ and the outputs in the same way. Graph neural networks have this permutation equivariance built in and transfer across network sizes [11], [12], [27]. The rotated coefficients (23) are natural edge features for such networks. Proposition 1 suggests building the common-rotation invariance into the output layer or the loss as well.

*Imperfect and aged channel knowledge.* Both MaPRIS and DNN-MaPRIS assume perfect channel knowledge. Apart from the aging experiments of Sections VII-F to VII-H, the results are for static channels. On a time-varying channel, the configuration is applied to an aged channel (Sections VI-C and VII-F). The networks could be trained on estimated or delayed channel matrices, with labels computed from the channels actually experienced. This could make them robust to estimation errors and aging by design, as robust symbol-level precoders are made robust to channel aging [25]. Channel prediction [31] is a complementary remedy.

*Objectives on the effective gain.* Corollary 1 suggests objectives defined directly on $\kappa_i$, such as the number of receivers that satisfy (20) or the smallest angular margin $\pi/M - |\mathrm{arg}\kappa_i|$. Such objectives could replace MaPRIS labels as training targets or, in smoothed form, serve as losses for training without a teacher, as in unsupervised learned precoders [22].

*Equal-latency and mobility evaluation.* Sections VII-F to VII-H illustrate the latency advantage with CPU measurements of a reference implementation and a single-snapshot aging model. It must still be verified on the intended platform. A complete experiment applies identical time-correlated channel trajectories to DNN-MaPRIS, MiPIP, converged MaPRIS and MaPRIS truncated to the same latency. It measures the run time of each on the intended platform, including input formation and the signaling of the phase indices. It reports the deadline-miss probability (30), the SER and BER as functions of the Doppler frequency, and the net throughput including the receiver-phase control channel, whose rate and latency are not modeled here. The SER and BER gains reported here therefore do not by themselves establish a gain in net throughput or spectral efficiency. The joint-decision variants, the hybrid and the warm-started mode of Sections VII-H and VII-I belong in the same comparison.

*Statistical scope.* The confidence intervals of Section VII-J quantify the sampling of channels for given trained networks. The repeated training runs of Sections VII-C, VII-G and VII-H quantify the variability of training. All results are for one network size, one channel law, three interference scenarios and one noise level. Other network sizes and channel laws, partially blocked own channels and measured channel trajectories remain to be examined.

## IX. CONCLUSION

This paper summarized the surrogate-symbol framework of [1] and showed that its detector input takes the compact form $\tilde{\tilde{\boldsymbol{s}}}_i = \left(\alpha_{ii} + |\boldsymbol{I}_i^{sur}| e^{j\boldsymbol{\Xi}_i^{eff}}\right) \boldsymbol{s}_i + \tilde{\boldsymbol{n}}_i$. In this form, the co-channel interference acts as an additional contribution to the desired symbol, with a complex coefficient that the transmit phases control without knowledge of the data. The representation yields the noise-free detection condition $|\mathrm{arg}\kappa_i| < \pi/M$, explains why errors are systematic within a coherence block, and reveals a common-rotation invariance that makes the optimal configuration non-unique. Building on this view, we proposed DNN-MaPRIS, which replaces the online iterative search of MaPRIS by one forward pass of small networks trained offline on MaPRIS labels. We also formulated the coherence-time budget that determines when this replacement pays off. On channels not seen in training, DNN-MaPRIS reduces the SER from 0.18 to 0.053 at medium CCI, which recovers about 80% of the gain of MaPRIS. This holds although only 38% of the predicted phases equal their labels, because a configuration only has to keep each effective gain inside its correct sector. At high CCI, it reduces the SER from 0.38 to 0.13, with the network trained at medium CCI. With all own channels blocked, it reduces the SER from 0.75 to 0.43, but remains behind MaPRIS stopped after one sweep. Joint-decision variants lower the SER to 0.031, 0.078 and 0.30 in the three scenarios, below MaPRIS stopped after one sweep. MaPRIS started from the sequential bank ends, on average, in better local maxima than from the all-zero configuration, with 18%–35% lower SERs. In a reference CPU implementation, the forward pass is 3.6 times faster than one MaPRIS sweep and 12 times faster than converged MaPRIS. With these decision times, it has lower error rates than all iterative searches at the investigated maximum Doppler frequencies of 300 Hz to 3 kHz at medium interference. At high interference and with blocked own channels, it does so at 1 kHz and 3 kHz. These error-rate gains do not by themselves establish a gain in net throughput, which also depends on the receiver-phase control channel. The next steps include lighter joint-decision stages and predictors trained specifically as initial configurations of MaPRIS.

## ACKNOWLEDGMENT

The author used artificial intelligence (AI) assistants (Claude, Anthropic; ChatGPT, OpenAI) to help draft and edit the text of all sections, to write the simulation code, to prepare the figures and tables, and to check the literature review of Section II and the bibliography. The author reviewed and verified all content and takes full responsibility for it.

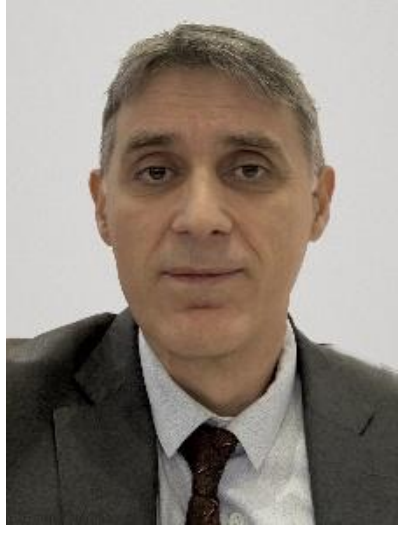

**ZEKERIYA UYKAN** (M’94–SM’10) received the B.S. and M.S. degrees (Hons.) from Istanbul Technical University (ITU), Istanbul, Turkey, in 1993 and 1996, respectively, and the Lic.Tech. (Hons.) and Dr.Tech. degrees from the Helsinki University of Technology (HUT, now Aalto University), Espoo, Finland, in 1998 and 2001, respectively, all in electrical engineering.

He was with the NOKIA Research Center (now Nokia-Bell Labs), Radio Comm. Laboratory, Helsinki, Finland, from July 2000 to April 2007, and Nokia Siemens Networks (now Nokia Solutions and Networks), Espoo, from April 2007 to December 2010. He was a Visiting Scholar with Stanford University, Stanford, CA, USA, from January 2002 to December 2002; a Visiting Scientist with Harvard University, Cambridge, MA, USA, from September 2008 to June 2009. He was with Dogus University, Istanbul, from September 2009 to September 2015, and has been with the American University of the Middle East, Egaila, Kuwait, since September 2014 where he is currently a Full Professor. His research interests include artificial intelligence, fuzzy systems and wireless communications.